\documentclass[12pt,preprintnumbers,nofootinbib,letterpaper]{article}
\pdfoutput=1
\usepackage{amsmath,amssymb,amsfonts,cite,xcolor,epsf,epsfig,epstopdf,graphics,booktabs,graphicx,mathtools,subcaption,physics,verbatim}
\def\thefootnote{*\arabic{footnote}}
\definecolor{ultramarine}{rgb}{0.07, 0.04, 0.56}
\definecolor{cadmiumgreen}{rgb}{0.0, 0.42, 0.24}
\definecolor{indigo(dye)}{rgb}{0.0, 0.25, 0.42}
\usepackage[linktocpage=true,breaklinks]{hyperref}
\hypersetup{
	colorlinks=true,
	citecolor=ultramarine,
	linkcolor=cadmiumgreen,
	urlcolor=indigo(dye),
}

\usepackage[utf8]{inputenc}

\numberwithin{equation}{section}

\usepackage{array}
\newcolumntype{P}[1]{>{\centering\arraybackslash}p{#1}}

\usepackage[shortlabels]{enumitem}

\usepackage{dcolumn}
\newcolumntype{M}[1]{>{\centering\arraybackslash}m{#1}}
\newcolumntype{N}{@{}m{0pt}@{}}

\usepackage{amsmath}
\usepackage{ulem}

\usepackage[utf8]{inputenc}
\usepackage[T1]{fontenc}
\usepackage{lmodern}
\usepackage{geometry}
\usepackage{amsmath,amssymb,amsthm,mathtools}
\usepackage{bm}
\usepackage{microtype}
\usepackage{physics}

\usepackage{indentfirst}
\providecommand{\GS}{\mathcal{G}_{S}}
\providecommand{\ThetaH}{\theta}
\providecommand{\mathscr}{\mathcal}

\newcommand{\Mpl}{M_{\rm Pl}}

\newcommand{\D}{{\rm d}}

\usepackage{tikz}

\begin{document}
	
	\begin{flushright} {\footnotesize RESCEU-35/26, YITP-26-183, IPMU26-0041} \end{flushright}

	\begin{center}
		
		\def\thefootnote{\fnsymbol{footnote}}
		
		\vspace*{.5cm}
		
		\resizebox{\textwidth}{!}{%
			\Large\bfseries
			Scalar and tensor Cherenkov radiation in Horndeski cosmology}
		\\[1cm]
		{
			Yu-Qi Dong$^{1,2}$\footnote{Electronic address: dongyq2023@lzu.edu.cn (corresponding author)}, Mohammad Ali Gorji$^{3}$\footnote{Electronic address: gorji@ibs.re.kr}, Shinji Mukohyama $^{4,5,6}$\footnote{Electronic address: shinji.mukohyama@resceu.s.u-tokyo.ac.jp}, 
			\\Pavel Petrov$^{3}$\footnote{Electronic address: p669590371@ibs.re.kr}, Georg Trenkler $^{3}$\footnote{Electronic address: gtrenkler@ibs.re.kr}
		}
		\\[.5cm]

		{\small\textit{$^{1}$Lanzhou Center for Theoretical Physics,
				Key Laboratory of Theoretical Physics of Gansu Province, 
				Key Laboratory of Quantum Theory and Applications of MoE, 
				Gansu Provincial Research Center for Basic Disciplines of Quantum Physics,
				Lanzhou University, Lanzhou 730000, China}}\\
		\vspace{0.25cm}
		{\small\textit{$^{2}$Institute of Theoretical Physics $\&$ Research Center of Gravitation,
				School of Physical Science and Technology,
				Lanzhou University, Lanzhou 730000, China}}\\
		\vspace{0.25cm}
		{\small\textit{$^{3}$Cosmology, Gravity, and Astroparticle Physics Group, Center for Theoretical Physics of the Universe, Institute for Basic Science (IBS), Daejeon, 34126, Korea}}\\
		\vspace{0.25cm}	
		{\small\textit{$^{4}$Research Center for the Early Universe (RESCEU), Graduate School of Science, The University of Tokyo,
				Hongo 7-3-1, Bunkyo-ku, Tokyo 113-0033, Japan}}\\
		\vspace{0.25cm}
		{\small\textit{$^{5}$Center for Gravitational Physics and Quantum Information, Yukawa Institute for Theoretical Physics, 
				Kyoto University, 606-8502, Kyoto, Japan}}\\
		\vspace{0.25cm}
		{\small\textit{$^{6}$Kavli Institute for the Physics and Mathematics of the Universe (WPI), The University of Tokyo Institutes for Advanced Study (UTIAS), The University of Tokyo, Kashiwa, Chiba 277-8583, Japan}}\\
		\vspace{0.25cm}
	\end{center}
	
	
	
	\begin{abstract}	
		We develop a unified classical and quantum framework for scalar and tensor gravitational Cherenkov radiation in Horndeski cosmology. For matter minimally coupled to the metric, we derive the interactions with the propagating gravitational modes and calculate the corresponding energy-loss rates. We show that the classical and quantum results agree in the appropriate point-particle limit, within the regime of validity of the theory. We find that derivative interactions involving $G_3$ can enable scalar Cherenkov radiation even when $G_4$ is constant and $G_5=0$, while $G_{4,X}$ and $G_5$ interactions can modify tensor propagation and allow tensor Cherenkov radiation. We also identify an additional scalar coupling, which allows even photons with a traceless energy-momentum tensor to emit scalar gravitational waves under suitable conditions. Finally, we examine how an additional cosmological matter component modifies scalar propagation and radiation.
	\end{abstract}
	
	
	\def\thefootnote{\arabic{footnote}}
	\setcounter{footnote}{0}

	\newpage
	
	\section{Introduction}\label{sec:introduction}

	The propagation of gravitational degrees of freedom provides a direct probe of the interactions underlying scalar-tensor gravity. Horndeski theory~\cite{Horndeski:1974wa, Deffayet:2011gz,Kobayashi:2011nu} supplies a broad framework in which a metric and a scalar field obey second-order field equations, encompassing models developed to describe both inflation and late-time cosmic acceleration. For reviews see Refs.~\cite{Langlois:2018dxi,Kobayashi:2019hrl}.
	On a cosmological background, the evolving scalar selects a preferred local rest frame, in which its derivative interactions can modify the kinetic normalization of scalar and tensor perturbations, and the propagation speed of either mode can differ from the speed of light measured by minimally coupled matter~\cite{Garriga:1999vw,Deffayet:2010qz,Bellini:2014fua,Bettoni:2016mij}.
	These differences can have observable consequences
	through both wave propagation and the transfer of energy between species.

	The joint observation of GW170817 and GRB 170817A placed a stringent bound on the relative propagation speeds of gravitational and electromagnetic signals~\cite{LIGOScientific:2017vwq,LIGOScientific:2017zic}, leading to strong restrictions on scalar-tensor models whose low-energy description applies in the observed frequency band~\cite{Creminelli:2017sry,Ezquiaga:2017ekz,Baker:2017hug,Sakstein:2017xjx}. Complementary information can be obtained from energy-loss processes. A particle moving faster than the phase velocity of a gravitational mode can emit that mode through gravitational Cherenkov radiation, provided that the corresponding interaction is nonzero. Early analyses established this mechanism in bimetric gravity and its potential to constrain subluminal gravity using high-energy cosmic rays~\cite{Caves:1980jn,Moore:2001bv}. Subsequent work examined Einstein-aether theory, tensor radiation in Horndeski models, ghost-free bigravity and Lorentz-violating gravity operators~\cite{Kostelecky:2015dpa,Elliott:2005va,Kimura:2011qn, Kiyota:2015dla, Kimura:2016voh, Artola:2024mky}. More recently, Cherenkov production of gravitons by a primordial thermal population has been studied as a source of a relic gravitational-wave background~\cite{Delgado:2025ext}. Interaction-dependent energy transfer also underlies complementary constraints from gravitational-wave decay into dark-energy fluctuations~\cite{Creminelli:2018xsv}.
	
	A geometric point of view provides an intuitive understanding of the kinematic origin of these processes. Effective metrics for perturbations have long been used to investigate propagation and causality in k-essence and related theories~\cite{Babichev:2007dw,Bruneton:2006gf}.
	Acoustic geometry describes wave propagation in media through two dual cones associated to their effective metric and its inverse: one for wave covectors and one for ray directions respectively. It relates supersonic motion to sound horizons and to the appearance of modes with negative energy as measured by the moving observer~\cite{Sawicki:2024ryt}. On a locally constant background, a uniformly moving particle can emit classical Cherenkov radiation into an isotropic, nondispersive mode if it outruns the mode. Its four-velocity then lies outside the mode's acoustic ray cone. The envelope of the emitted wavefronts forms a Mach cone, whose normals give the wave-vector directions for which the wave phase stays constant along the particle's trajectory. This geometry sets the emission threshold and directions, while the resulting radiative rate additionally depends on the interaction between the particle and the mode.
	
	The connection between this kinematics and processes involving negative-energy excitations has also been examined~\cite{Babichev:2024uro}. Applying these ideas to scalar-tensor gravity requires identifying the physical propagating modes. Kinetic mixing can make this reduction nontrivial~\cite{Bettoni:2015wta,Dalang:2020eaj,Kubota:2022lbn}, and on general Horndeski backgrounds the characteristic polynomial need not factor completely into quadratic effective metric cones~\cite{Reall:2021voz}. The homogeneous and isotropic backgrounds considered here permit a mode-by-mode treatment of both the radiative scalar and tensor sectors.
	
	The existence of an allowed emission direction is only one ingredient in an energy-loss prediction. The emitted power also depends on the source coupling, the normalization of the radiative mode and the available momentum range. This distinction is especially relevant for scalar radiation. The possibility of scalar gravitational Cherenkov emission was recognized early in scalar-tensor gravity~\cite{Wagoner:1970vr} and in Galileon models~\cite{Nicolis:2008in}. Scalar Cherenkov losses in conformally coupled k-essence, where the leading scalar source is proportional to the trace of the matter energy-momentum tensor were computed in Ref.~\cite{Dalang:2021sgi}. In more general scalar-tensor theories, eliminating scalar-metric mixing can generate additional matter-dependent terms~\cite{Deffayet:2010qz,Bettoni:2015wta}. Their contribution must be derived from the coupled action before the radiation rate can be inferred. In particular, the vanishing of the Maxwell stress-tensor trace alone does not determine whether photons can source the physical scalar mode on a cosmological background.
	
	The range of validity of the theory is equally consequential. In the leading classical calculation with constant propagation speed and a point source, the integrated loss is quadratically sensitive to the upper end of the emission spectrum~\cite{Dalang:2021sgi}. Extrapolating this spectrum requires control over the interaction and dispersion relation throughout that range. The distinction between a low-frequency propagation speed and its behavior near the cutoff has been emphasized in the interpretation of multimessenger bounds~\cite{deRham:2018red}. Local recovery of general relativity can also reduce Cherenkov losses, as demonstrated in relativistic MOND models~\cite{Milgrom:2011qt}. A quantitative bound therefore requires the radiation band to lie within the regime where the adopted background, linear response and effective interactions are reliable, together with a treatment of recoil when the emitted momentum is appreciable. Here, we provide the general theoretical framework as a first step toward determining numerical bounds for specific models and physical setups. 
	
	In this work we calculate scalar and tensor gravitational Cherenkov radiation in Horndeski theory on Friedmann-Lema\^{\i}tre-Robertson-Walker (FLRW) backgrounds, with matter minimally coupled to the spacetime metric. We derive the radiative equations and source couplings from a common perturbative action, and compute the energy-loss using both retarded classical fields and a leading-order quantum calculation. We show that the quantum results recover the classical point-particle rates when the emitted waves cannot resolve the source and recoil does not significantly affect the emission kinematics or amplitude.
	
	For scalar radiation, we isolate the couplings to the matter trace and to an additional stress-tensor combination selected by the cosmological frame. We examine the resulting emission by massive sources and photons, keeping the dependence on the permitted radiation band explicit. We also include a dynamical k-essence matter component in the cosmological background and determine how it modifies the scalar propagation and source response. The resulting expressions provide a basis for assessing Cherenkov radiation under specified assumptions about the background, source and validity range of the theory.

	The outline of the paper is as follows: Section~\ref{sec: The model} introduces the theory and derives the reduced perturbative action. Section~\ref{sec: classical} presents the classical calculation, and Section~\ref{sec: QFT} develops the quantum treatment and its point-particle limit. Section~\ref{sec: matter} includes cosmological matter, and Section~\ref{sec: summary} discusses the conclusions. Some technical details are presented in Appendices~\ref{app:horndeski-coefficients} and~\ref{app:Classical Calculation of dE/dt}. The photon calculation is presented in Appendix~\ref{app:photon-source}.
	
	In this paper, unless explicitly stated otherwise in the equations, we adopt the natural units with $c=\hbar=1$ and the metric signature $(-,+,+,+)$. The indices $(a,b,c,d)$ denote four-dimensional spacetime indices, ranging from $(0,1,2,3)$, while the indices $(i,j,k,l)$ represent three-dimensional spatial indices, ranging from $(1,2,3)$. Here, the index 0 corresponds to the time direction, and $(1,2,3)$ correspond respectively to the spatial directions $(+x,+y,+z)$. Equivalently, $(x,y,z)$ are sometimes used in place of $(1,2,3)$ to denote the spatial components. Throughout the perturbative calculation, spacetime
	indices are raised and lowered with the background metric $\bar{g}_{ab}$.
	
	\section{The model}
	\label{sec: The model}
	
	We consider the following physical scenario in Horndeski theory: a particle propagating through a cosmological background emits gravitational Cherenkov radiation because its velocity exceeds the propagation speed of a scalar or tensor gravitational mode to which it couples, thereby losing energy. Our goal is to calculate the corresponding energy loss rate of the particle due to gravitational Cherenkov radiation. This process involves the following types of fields:
	\begin{eqnarray}
		\label{Involves the types of fields}
		g_{ab}=\bar{g}_{ab}+h_{ab}, 
		\quad
		\phi=\bar{\phi}+\varphi,
		\quad
		\Psi_{M}.
	\end{eqnarray}
	Here, $\phi$ denotes the scalar field in Horndeski theory. We assume that the particle propagates on a FLRW background $(\bar{g}_{ab},\bar{\phi})$ sourced solely by the Horndeski sector. Because the particle emits gravitational Cherenkov radiation, we also need to introduce perturbations $h_{ab}$ and $\varphi$ associated with the metric and scalar field, respectively. The particle is modeled by a weak, localized matter field $\Psi_M$ in the point-particle limit. Accordingly, this scenario is described by the following action:
	\begin{eqnarray}
		\label{action of the physical scenario}
		S\left[g_{ab},\phi,\Psi_{M}\right]\; 
		= 
		S_{\rm H}\left[g_{ab},\phi\right] 
		+S_{M}\left[g_{ab},\Psi_{M}\right],
	\end{eqnarray}
	where $S_{\rm H}$ denotes the Horndeski action, and $S_{M}$ is the matter action for $\Psi_{M}$. The matter field $\Psi_M$ is assumed to be minimally coupled to the metric.
	
	We assume that the localized matter field $\Psi_M$ does not contribute to the cosmological background. In Sec.~\ref{sec: matter}, we extend the analysis to include a separate cosmological matter component. The background equations are given by
	\begin{eqnarray}
		\label{background solution of the physical scenario}
		\mathcal{E}^{(g)}_{ab}\left[\bar{g}_{ab},\bar{\phi}\right]=0,
		\quad
		\mathcal{E}^{(\phi)}\left[\bar{g}_{ab},\bar{\phi}\right]=0,
	\end{eqnarray}
	where $\mathcal{E}^{(g)}_{ab}$ and $\mathcal{E}^{(\phi)}$ are the corresponding Euler-Lagrange operators.
	
	To study fluctuations around the background $(\bar{g}_{ab},\bar{\phi})$, we count both $h_{ab}$ and $\varphi$ as first order in a formal expansion parameter $h\ll1$, while treating $\bar{g}_{ab}$ and $\bar{\phi}$ as
	zeroth-order background fields. In addition, we assume that the energy loss due to gravitational Cherenkov radiation is dominated by radiation modes with angular frequencies much higher than the characteristic expansion rate of the cosmological background, $H$. This separation of scales allows us to adopt the high-frequency approximation, in which the characteristic frequency $f_H$ of $h_{ab}$ and $\varphi$ satisfies $2\pi f_H\gg H$. Furthermore, within the effective field theory (EFT) framework, we require the cutoff scale to be much higher than $H$, so that the high-frequency approximation can be applied within the regime of validity of the theory. 
	
	To obtain the field equations linear in $h_{ab}$ and $\varphi$, we retain the Horndeski action to quadratic order in these perturbations. We do not expand in the matter field $\Psi_M$. Instead, treating its energy-momentum tensor as first order in the perturbative expansion, we retain the matter action only through linear order in $h$. The resulting perturbative action is
	\begin{eqnarray}
		\label{action expand of the physical scenario}
		S_{\rm pert} =
		S_{\rm H}^{(2)}\left[\bar{g}_{ab},\bar{\phi},h_{ab},\varphi\right]
		+S_{M}^{(0)}\left[\bar{g}_{ab},\Psi_{M}\right]
		+S_{M}^{(1)}\left[\bar{g}_{ab},\Psi_{M},h_{ab}\right],
	\end{eqnarray}
	where the superscripts count orders in $h_{ab}$ and $\varphi$, not in $\Psi_M$. Varying $S_{\rm pert}$ with respect to $h_{ab}$ and $\varphi$, we obtain the leading-order field equations:
	\begin{eqnarray}
		\label{perturbations equations approximation of the physical scenario}
		\mathcal{E}^{(g,1)}_{ab}\left[\bar{g}_{ab},\bar{\phi},h_{ab},\varphi\right]
		=
		\delta T^{(M,0)}_{ab}\left[\bar{g}_{ab},\Psi_{M}\right],
		\quad
		\mathcal{E}^{(\phi,1)}\left[\bar{g}_{ab},\bar{\phi},h_{ab},\varphi\right]
		=0.
	\end{eqnarray}
	Here, $\delta T^{(M)}_{ab}$ denotes the energy-momentum tensor of the matter field $\Psi_M$, obtained by varying $S_M$ with respect to the metric. The symbol $\delta$ indicates that the localized source does not contribute to the cosmological background. Within the point-particle approximation, a massive particle can be modeled by taking the point-particle limit of a scalar field. For a photon, we instead consider the Maxwell action. In both cases, the metric enters the matter action algebraically, without derivatives. Therefore, $\delta T^{(M,1)}_{ab}\sim h\,\delta T^{(M,0)}_{ab}$, so the omitted $S_M^{(2)}$ contributes only at higher order in the weak-source expansion.
	
	For the action in Eq. (\ref{action expand of the physical scenario}), $S_{\rm H}^{(2)}$ can be regarded as the free gravitational sector, while $S_M^{(0)}$ describes the matter action evaluated on the background metric. The term $S_M^{(1)}$ then characterizes the interaction between matter and gravity. To derive the explicit form of $S_{\rm H}^{(2)}$, we consider the full Horndeski action \cite{Kobayashi:2011nu}:
	\begin{eqnarray}
		\label{Horndeski action}
		S_{\rm H} = \frac{\Mpl^2}{2}\; \int \D^4x \sqrt{-g}
		~\left[
		\mathcal{L}_{2}
		+\mathcal{L}_{3}
		+\mathcal{L}_{4}
		+\mathcal{L}_{5}
		\right],
	\end{eqnarray}
	where $\Mpl\coloneqq 1/\sqrt{8\pi G}$, $g \coloneqq \det(g_{ab})$, and
	\begin{align}
		\label{G2}
		\mathcal{L}_{2}
		&=\!G_{2}\left(\phi,X\right),
		\\
		\label{G3}
		\mathcal{L}_{3}
		&=
		-G_{3}\left(\phi,X\right)\Box \phi,
		\\
		\label{G4}
		\mathcal{L}_{4}
		&=
		G_{4}\left(\phi,X\right)R
		+G_{4,X}
		\left[
		\left(\Box \phi\right)^2
		-\left(\nabla_{a}\nabla_{b}\phi\right)^2
		\right],
		\\
		\label{G5}
		\mathcal{L}_{5}
		&=
		G_{5}\left(\phi,X\right)G_{ab}\nabla^{a}\nabla^{b}\phi
		-\frac{G_{5,X}}{6}
		\left[
		\left(\Box \phi\right)^3
		-3\left(\Box \phi\right)\left(\nabla_{a}\nabla_{b}\phi\right)^2
		+2\left(\nabla_{a}\nabla_{b}\phi\right)^3
		\right].
	\end{align}
	Here, $R$ is the Ricci scalar, and $G_{ab}$ is the Einstein tensor. $G_{2}$, $G_{3}$, $G_{4}$ and $G_{5}$ are functions of $\phi$ and $X$, where $X\coloneqq -\frac{1}{2}\nabla^{a}\phi\nabla_{a}\phi$. $G_{3,\phi} \coloneqq \partial{G_{3}}/\partial \phi$, $G_{3,X} \coloneqq \partial{G_{3}}/\partial X$, $G_{3,XX} \coloneqq \partial^{2}{G_{3}}/\partial X^2$, and so on. In addition, $\left(\nabla_{a}\nabla_{b}\phi\right)^2 \coloneqq\nabla_{a}\nabla_{b}\phi\nabla^{a}\nabla^{b}\phi$ and $\left(\nabla_{a}\nabla_{b}\phi\right)^3 \coloneqq \nabla_{a}\nabla_{b}\phi \nabla^{b}\nabla^{c}\phi \nabla_{c}\nabla^{a}\phi$. 
	When considering perturbations of the action, we work in the unitary gauge, in which $\varphi=0$. We assume $\dot{\bar{\phi}}\neq0$ and $\Theta\neq0$ throughout the interval considered, where a dot denotes time derivative and $\Theta$ is defined by Eq.~(\ref{def-Theta}). We further impose appropriate gauge conditions to completely fix the residual coordinate freedom. The metric can then be written in the following form:
	\begin{eqnarray}
		\label{ds}
		\D{s}^2
		=
		-N^2 \D t^2 + H_{ij}\left({\D}x^{i}+N^{i}{\D}t\right)
		\left({\D}x^{j}+N^{j}{\D}t\right),
	\end{eqnarray}
	where
	\begin{eqnarray}
		\label{N,H}
		N=1+\alpha,
		\quad
		N_{i}=\partial_{i}\beta,
		\quad
		H_{ij}=a^{2}(t)e^{2\zeta}
		\left(e^{\gamma}\right)_{ij}.
	\end{eqnarray}
	Here, $a(t)$ is the scale factor, which depends only on time, and the background metric $\bar{g}_{ab}$ can be read off as ${\D}s^2=-{\D}t^2+a^{2}\left(t\right)\delta_{ij}{\D}x^{i}{\D}x^{j}$. Here, $\alpha$, $\beta$, and $\zeta$ are scalar perturbations, while $\gamma_{ij}$ denotes the transverse-traceless tensor perturbation, satisfying $\partial^i\gamma_{ij}=0$ and $\delta^{ij}\gamma_{ij}=0$. Since Horndeski theory has no propagating vector degrees of freedom, vector perturbations are not relevant to the gravitational Cherenkov radiation considered here and are therefore omitted. Substituting Eq. (\ref{ds}) into the Horndeski action (\ref{Horndeski action}) and expanding to second order in the perturbations, we find that the scalar and tensor sectors decouple. $S_{\rm H}^{(2)}$ can therefore be decomposed as
	\begin{eqnarray}
		\label{S2H=S2T+S2S}
		S_{\rm H}^{(2)}=S^{(2)}_{T}+S^{(2)}_{S},
	\end{eqnarray}
	where $S^{(2)}_{T}$ and $S^{(2)}_{S}$ are the quadratic actions for the tensor and scalar sectors, respectively.
	
	For the tensor sector, $S^{(2)}_{T}$ is given by \cite{Kobayashi:2011nu}
	\begin{eqnarray}
		\label{S2T}
		S^{(2)}_{T}
		=
		\frac{1}{8}
		\int {\D}t {\D}^3x~a^3
		\left[
		\mathcal{G}_{T} \dot{\gamma}^{2}_{ij}
		-\frac{\mathcal{F}_{T}}{a^2}\left(\partial_{k}\gamma_{ij}\right)^2	
		\right],
	\end{eqnarray}
	where a dot denotes derivative with respect to time $t$, $\dot{\gamma}^{2}_{ij}\coloneqq\sum_{ij}\dot{\gamma}_{i,j}\dot{\gamma}_{ij}$, $\left(\partial_{k}\gamma_{ij}\right)^2 \coloneqq \sum_{i,j,k}\partial_{k}\gamma_{ij}\partial_{k}\gamma_{ij}$. Similar definitions introduced below are to be understood in the same way. In addition,
	\begin{align}
		\label{FT}
		\mathcal{F}_{T}
		&\coloneqq
		\Mpl^2\left[G_{4}-X\left(\ddot{\bar{\phi}}G_{5,X}+G_{5,\phi}\right)\right],
		\\
		\label{GT}
		\mathcal{G}_{T}
		&\coloneqq
		\Mpl^2\left[G_{4}-2XG_{4,X}-X\left(H\dot{\bar{\phi}}G_{5,X}-G_{5,\phi}\right)\right].
	\end{align}
	In the perturbative expressions above, all quantities entering $\mathcal{F}_{T}$ and $\mathcal{G}_{T}$ are evaluated on the FLRW background. Hereafter, background quantities will be understood as such from the context unless otherwise specified. Accordingly,
	\begin{eqnarray}
		\label{cT,stable}
		c_{T}^2 \coloneqq \frac{\mathcal{F}_{T}}{\mathcal{G}_{T}}, 
		\quad
		\mathcal{G}_{T}>0,
		\quad
		\mathcal{F}_{T}>0
	\end{eqnarray}
	characterize the propagation speed of tensor gravitational waves, the no-ghost condition, and the absence of gradient instability, respectively. 
	
	For the scalar sector, we have \cite{Kobayashi:2011nu}
	\begin{eqnarray}
		\label{S2S}
		S^{(2)}_{S}
		=
		\int {\D}t {\D}^3x~a^3
		\Big[
		\!\!\!&-&\!\!\!
		3\mathcal{G}_{T}\dot{\zeta}^2	
		+\frac{\mathcal{F}_{T}}{a^2}\left(\partial_{i}\zeta\right)^2
		+\Sigma \alpha^2
		-\frac{2\Theta}{a^2} \alpha \Delta\beta
		\nonumber \\
		\!\!&+&\!\!
		\frac{2\mathcal{G}_{T}}{a^2}\dot{\zeta}\Delta\beta
		+6\Theta\alpha\dot{\zeta}
		-\frac{2\mathcal{G}_{T}}{a^2}\alpha\Delta \zeta
		\Big].
	\end{eqnarray}
	Here, $\Delta\coloneqq\delta^{ij}\partial_i\partial_j$ denotes the spatial Laplacian, while $\Sigma$ and $\Theta$ are background coefficients whose explicit expressions are given in Appendix~\ref{app:horndeski-coefficients}.
	
	Having established the explicit form of $S_{\rm H}^{(2)}$, we proceed to analyze the interaction term $S_M^{(1)}$. By the definition of the matter energy-momentum tensor, the interaction term can be written as
	\begin{eqnarray}
		\label{SM1=hT}
		S_{M}^{(1)}
		=
		\frac{1}{2}\int {\D}^4x~a^3
		\delta T^{ab} h_{ab}.
	\end{eqnarray}
	Since only $\delta T^{(M,0)}_{ab}$ will be needed in the following analysis, we denote it simply by $\delta T_{ab}$, i.e., $\delta T_{ab} \coloneqq \delta T^{(M,0)}_{ab}$. We further define 
	\begin{eqnarray}
		\label{rho,j,t}
		\rho \coloneqq \delta T^{00},
		\quad
		j^{i} \coloneqq \delta T^{0i},
		\quad
		\tau \coloneqq a^2 \delta_{ij} \delta T^{ij}.
	\end{eqnarray}
	Expanding $S_{M}^{(1)}$ to linear order in the metric perturbation then gives
	\begin{eqnarray}
		\label{SM1 expand}
		S_{M}^{(1)}
		=
		\int {\D}^4x~a^3
		\left(
		-\rho \alpha
		+ j^{i}\partial_{i}\beta
		+ \tau \zeta
		+\frac{1}{2}a^2 \delta T^{ij}\gamma_{ij}\right).
	\end{eqnarray}
	Using actions (\ref{S2S}) and (\ref{SM1 expand}) in the total perturbative action (\ref{action expand of the physical scenario}), variation with respect to $\alpha$ and $\beta$, respectively, yields
	\begin{align}
		\label{alpha equation}
		\Sigma\alpha
		-\Theta\frac{\Delta \beta}{a^2}
		+3\Theta\dot{\zeta}
		-\mathcal{G}_{T}\frac{\Delta\zeta}{a^2}
		&=
		\frac{\rho}{2},
		\\
		\label{beta equation}
		\Delta
		\left(
		\Theta\alpha
		-\mathcal{G}_{T}\dot{\zeta}
		\right)
		&=-\frac{a^2}{2}\partial_{i}j^{i}.
	\end{align}
	From the above equations, we obtain
	\begin{align}
		\label{alpha}
		\alpha
		&=
		\frac{\mathcal{G}_{T}}{\Theta}\dot{\zeta}
		-\frac{a^2}{2\Theta}\Delta^{-1}\partial_{i}j^{i},
		\\
		\label{beta}
		\beta
		&=
		-\frac{\mathcal{G}_{T}}{\Theta}\zeta+a^2\left(\frac{\Sigma\mathcal{G}_{T}}{\Theta^2}+3\right)\Delta^{-1}\dot{\zeta}
		-\frac{a^2}{2\Theta}\Delta^{-1}\rho
		-\frac{\Sigma a^4}{2\Theta^{2}}\Delta^{-2}\partial_{i}j^{i}.
	\end{align}
	Using the above results and integrating out the nondynamical variables $\alpha$ and $\beta$, the perturbative action (\ref{action expand of the physical scenario}) reduces to
	\begin{eqnarray}
		\label{finally action expand of the physical scenario}
		S_{\rm pert}
		=
		S_{T}^{(2)}
		+S_{S,\mathrm{red}}^{(2)}
		+S_{M}^{(0)}
		+S^{(T)}_{\mathrm{int}}
		+S^{(S)}_{\mathrm{int}}
		+S^{(M)}_{\mathrm{self}}.
	\end{eqnarray}
	Here, $S_T^{(2)}$ remains defined as in Eq. (\ref{S2T}), while $S_M^{(0)}$ continues to denote the matter action evaluated on the background metric. 
	To distinguish it from $S_S^{(2)}$ before elimination of $\alpha$ and $\beta$, we denote the part of the reduced action that is quadratic in the scalar perturbation $\zeta$ by $S_{S,\mathrm{red}}^{(2)}$. The terms $S^{T}_{\mathrm{int}}$ and $S^{S}_{\mathrm{int}}$ describe the interactions of the matter energy-momentum tensor with the tensor and scalar perturbations, respectively, while $S^{(M)}_{\mathrm{self}}$ denotes the part quadratic in the matter energy-momentum tensor. Specifically,
	\begin{eqnarray}
		\label{S2S new}
		S_{S,{\rm red}}^{(2)}
		=
		\int {\D}t {\D}^3x~a^3
		\left[
		\mathcal{G}_{S} \dot{\zeta}^{2}
		-\frac{\mathcal{F}_{S}}{a^2}\left(\partial_{k}\zeta\right)^2	
		\right],
	\end{eqnarray}
	where
	\begin{align}
		\label{FS}
		\mathcal{F}_{S}
		&\coloneqq
		\frac{1}{a}\frac{{\D}}{{\D}t}
		\left(
		\frac{a}{\Theta}\mathcal{G}_{T}^2
		\right)
		-\mathcal{F}_{T},
		\\
		\label{GS}
		\mathcal{G}_{S}
		&\coloneqq
		\frac{\Sigma}{\Theta^{2}}\mathcal{G}_{T}^{2}+3\mathcal{G}_{T}.
	\end{align}
	Accordingly,
	\begin{eqnarray}
		\label{cS,stable}
		c_{S}^2 \coloneqq \frac{\mathcal{F}_{S}}{\mathcal{G}_{S}},
		\quad
		\mathcal{G}_{S}>0, 
		\quad
		\mathcal{F}_{S}>0,
	\end{eqnarray}
	characterize the propagation speed of scalar gravitational waves, the no-ghost condition, and the absence of gradient instability, respectively. 
	
	For the matter-gravity interaction terms, we have
	\begin{align}
		\label{STint}
		S^{(T)}_{\mathrm{int}}
		&=
		\frac{1}{2}\int {\D}t {\D}^3x~
		a^5~\delta T^{ij}\gamma_{ij},
		\\
		\label{SSint}
		S^{(S)}_{\mathrm{int}}
		&=
		\int {\D}t {\D}^3x~a^3
		\left[
		-A\rho\dot{\zeta}
		-Aj^{i}\partial_{i}\zeta
		+\tau\zeta
		+Ba^{2}j^{i}\partial_{i}\Delta^{-1}\dot{\zeta}
		\right],
	\end{align}
	where,
	\begin{eqnarray}
		\label{A,B}
		A\coloneqq \frac{\mathcal{G}_{T}}{\Theta},
		\quad
		B\coloneqq
		\frac{\mathcal{G}_{S}}{\mathcal{G}_{T}}.
	\end{eqnarray}
	Finally,
	\begin{eqnarray}
		\label{SMself}
		S^{(M)}_{\mathrm{self}}
		=
		\int {\D}t {\D}^3x~a^3
		\left[
		\frac{a^2}{2\Theta}\rho\Delta^{-1}\partial_{i}j^{i}
		+\frac{\Sigma a^4}{4\Theta^2}
		\left(
		\Delta^{-1}\partial_{i}j^{i}
		\right)^2
		\right],
	\end{eqnarray}
	although this expression will not be used in the following analysis. In the subsequent classical and quantum-field-theoretic analyses, the action (\ref{finally action expand of the physical scenario}) will serve as the starting point for our calculations.	
	
	\section{Classical calculation of Cherenkov radiation}
	\label{sec: classical}
	
	In this section, we use a classical approach to calculate the energy-loss rate of a particle due to scalar and tensor gravitational Cherenkov radiation in Horndeski theory.
	
	\subsection{Scalar Cherenkov radiation}\label{sec: classical scalar}
	We first consider scalar Cherenkov radiation. Since scalar and tensor gravitational perturbations decouple at the order considered, we restrict the action (\ref{finally action expand of the physical scenario}) to the scalar sector:
	\begin{eqnarray}
		\label{finally action expand of the physical scenario scalar case}
		\left.S_{\rm pert}\right|_{\gamma_{ij}=0}
		=
		S_{S,\mathrm{red}}^{(2)}
		+S_M^{(0)}
		+S_{\mathrm{int}}^{(S)}
		+S_{\mathrm{self}}^{(M)}.
	\end{eqnarray}
	
	\subsubsection{Scalar wave equation and its solution}
	
	Varying the above action with respect to $\zeta$, we obtain the following equation:
	\begin{eqnarray}
		\label{Scalar perturbation equation in scalar case}
		2\left[
		\frac{1}{a^3}\frac{{\D}}{{\D}t}\left(a^3 \mathcal{G}_{S}\dot{\zeta}\right)
		-\frac{\mathcal{F}_{S}}{a^2}\Delta\zeta
		\right]
		=	
		\frac{1}{a^3}\frac{{\D}}{{\D}t}\left(a^3 A \rho\right)
		+A\partial_{i}j^{i}
		+\tau
		+\frac{1}{a^3}\Delta^{-1}\frac{{\D}}{{\D}t}\left(a^5 B \partial_{i}j^{i}\right).	
	\end{eqnarray}
	The above equation can be further simplified on shell by using the covariant conservation of the matter energy-momentum tensor, which follows from the assumption that the matter fields are minimally coupled to the metric. At the order considered, we use the conservation equation with respect to the background metric $\bar{g}_{ab}$, which gives
	\begin{eqnarray}
		\label{conservation equation of matter}
		\dot{\rho}+\partial_{i}j^{i}+3H\rho+H\tau=0.	
	\end{eqnarray}
	
	Consequently, the first three terms on the right-hand
	side of Eq. (\ref{Scalar perturbation equation in scalar case})
	can be simplified to
	$\dot{A}\rho+(1-HA)\tau$.
	Using Eq. (\ref{conservation equation of matter}) for
	the remaining term, we obtain
	\begin{eqnarray}
		\label{Scalar perturbation equation in scalar case simpilfy 1}
		2\left[
		\frac{1}{a^3}\frac{\D}{\D t}
		\left(a^3\mathcal{G}_S\dot{\zeta}\right)
		-\frac{\mathcal{F}_S}{a^2}\Delta\zeta
		\right]
		=
		\dot{A}\rho+(1-HA)\tau
		-\frac{1}{a^3}\Delta^{-1}\frac{\D}{\D t}
		\left[
		a^5B\left(\dot{\rho}+3H\rho+H\tau\right)
		\right].
	\end{eqnarray}
	Using the following field redefinition
	\begin{eqnarray}
		\label{zeta bar}
		\bar{\zeta}
		\coloneqq
		\zeta
		+\frac{a^2}{2\mathcal{G}_{T}}\Delta^{-1}\rho,
	\end{eqnarray}
	the above equation can be rewritten as
	\begin{align}
		\label{Scalar perturbation equation in scalar case simpilfy 2}
		\begin{split}
			2\left[
			\frac{1}{a^3}\frac{\D}{\D t}
			\left(a^3\mathcal{G}_S\dot{\bar{\zeta}}\right)
			-\frac{\mathcal{F}_S}{a^2}\Delta\bar{\zeta}
			\right]
			&=
			\left(\dot{A}-\frac{\mathcal{F}_S}{\mathcal{G}_T}\right)\rho
			+(1-HA)\tau
			\\
			&-\frac{1}{a^3}\Delta^{-1}\frac{\D}{\D t}
			\left[
			a^5\frac{\mathcal{G}_S}{\mathcal{G}_T}
			\left(
			\left(H+\frac{\dot{\mathcal{G}}_T}{\mathcal{G}_T}\right)\rho
			+H\tau
			\right)
			\right].
		\end{split}
	\end{align}
	The matter-dependent terms on the right-hand side now involve only two diagonal components of the energy-momentum tensor: its time-time component $\rho$ and the trace of its spatial components $\tau$. The last term on the right-hand side is nonlocal in space. In the following, we assume that its contribution is negligible compared with the first two terms, namely,
	\begin{eqnarray}
		\label{Sloc/Snl}
		\left|
		\frac{1}{a^3}\Delta^{-1}\frac{\D}{\D t}
		\left[
		a^5\frac{\mathcal{G}_S}{\mathcal{G}_T}
		\left(
		\left(H+\frac{\dot{\mathcal{G}}_T}{\mathcal{G}_T}\right)\rho
		+H\tau
		\right)
		\right]
		\right|
		\ll
		\left|
		\left(\dot{A}-\frac{\mathcal{F}_S}{\mathcal{G}_T}\right)\rho
		+(1-HA)\tau
		\right|.
	\end{eqnarray}
	Due to $\Delta^{-1}$ on the left hand side, this condition is expected to hold for modes with sufficiently short wavelengths. 
	Neglecting the nonlocal term and introducing
	\begin{align}
		\label{deltaB}
		\begin{split}
			\delta T
			&\coloneqq
			-\delta T^{00}
			+a^{2}\delta_{ij}\delta T^{ij}
			=-\rho+\tau,
			\\
			\delta\mathcal{B}
			&\coloneqq
			\delta T^{00}
			+a^{2}\delta_{ij}\delta T^{ij}
			=\rho+\tau,
		\end{split}
	\end{align}
	the above equation can be rewritten in the
	high-frequency approximation as
	\begin{eqnarray}
		\label{Scalar perturbation equation in scalar case simpilfy 3}
		\ddot{\bar{\zeta}}
		-\frac{c_{S}^2}{a^2}\Delta\bar{\zeta}
		=
		\frac{1}{4\mathcal{G}_{S}}
		\Big(
		Q_T\delta T-Q_B\delta\mathcal{B}
		\Big),
	\end{eqnarray}
	where
	\begin{align}
		\label{QB}
		\begin{split}
			Q_T
			&\coloneqq
			1-\frac{\mathcal{F}_{T}}{\mathcal{G}_{T}}
			+\frac{\dot{\mathcal{G}}_{T}}{\Theta},
			\\
			Q_B
			&\coloneqq
			\frac{2H\mathcal{G}_{T}+\dot{\mathcal{G}}_{T}}{\Theta}
			-1-\frac{\mathcal{F}_{T}}{\mathcal{G}_{T}}.
		\end{split}
	\end{align}

	Our aim is to study the scalar gravitational Cherenkov energy loss of a particle at a scale much smaller than the Hubble radius. We consider a time interval $T$ satisfying $\omega T\gg1$ and $HT\ll1$, where $\omega$
	is the physical frequency of the emitted gravitational wave. We also assume that the other background
	coefficients vary negligibly over this interval. Consequently, the scale factor can be treated as approximately constant during the process. One may approximate $a(t)=a(t_{0})$, and, after an appropriate rescaling of spatial coordinates, set $a(t_{0})=1$ without loss of generality. In the following analysis of this section, we will adopt this choice throughout.
	
	We assume that the particle can be approximated as a structureless point particle. Accordingly, its energy-momentum tensor takes the standard point-particle form
	\begin{eqnarray}
		\label{delta Tab}
		\delta T_{ab}\left(t,\vec{x}\right)
		=
		\frac{P_{a}P_{b}}{P^{0}}\delta^{(3)}\left(\vec{x}-\vec{x}_{p}(t)\right),
	\end{eqnarray}
	where $P^{a} \coloneqq m u^{a}=\left(\gamma m, \gamma m \vec{v}\right)$ is the four-momentum of the particle. Here, $m$, $u^{a}$, and $\vec{v}$ denote the particle’s mass, four-velocity, and three-velocity, respectively, and $\gamma \coloneqq 1/\sqrt{1-v^2}$. The function $\vec{x}_{p}(t)$ describes the particle’s trajectory. In the case of gravitational Cherenkov radiation considered here, we assume that the particle's energy loss over the interval $T$ is small, $|\dot E|T\ll E$, where $E$ is the particle's energy.
	Its velocity can therefore be treated as constant when calculating the radiation rate. Accordingly, we consider the case in which the particle moves uniformly along the $+x$-axis with speed $v$. In this case, $\rho$ and $\tau$ satisfy
	\begin{align}
		\label{rho}
		\rho
		&=
		\gamma m \delta\left(x-vt\right)\delta\left(y\right)\delta\left(z\right),
		\\
		\label{tau}
		\tau
		&=
		\gamma m v^2 \delta\left(x-vt\right)\delta\left(y\right)\delta\left(z\right).
	\end{align}
	Therefore, the source term in Eq. (\ref{Scalar perturbation equation in scalar case simpilfy 3}) takes the form
	\begin{align}
		\label{S in Horndeski scalar}
		\begin{split}
			S\left(t, \vec{x}\right)
			&\coloneqq
			\frac{1}{4\mathcal{G}_{S}}
			\Big(
			Q_{T}\delta T
			-Q_{B} \delta\mathcal{B}
			\Big)
			\\
			&=
			\frac{\gamma m}{4\mathcal{G}_{S}}
			\Big[
			Q_{T}\left(v^2-1\right)
			-Q_{B} \left(v^2+1\right)
			\Big]
			\delta\left(x-vt\right)\delta\left(y\right)\delta\left(z\right)
			\\
			&=
			-q_{s}\gamma m \left(v^2+n_{s}\right)
			\delta\left(x-vt\right)\delta\left(y\right)\delta\left(z\right).
		\end{split}
	\end{align}
	Here, 
	\begin{align}
		\label{qs}
		q_{s}
		&\coloneqq
		-\frac{1}{4\mathcal{G}_{S}}\left(Q_{T}-Q_{B}\right),
		\\
		\label{ns}
		n_{s}
		&\coloneqq
		\frac{Q_{B}+Q_{T}}{Q_{B}-Q_{T}}.
	\end{align}
	
	The definition of $n_s$ assumes $Q_B\neq Q_T$.	When $Q_B=Q_T$, we use the source written directly in terms of $Q_T$ and $Q_B$. The waveform of the scalar gravitational radiation can be obtained by solving Eq. (\ref{Scalar perturbation equation in scalar case simpilfy 3}) with the retarded solution for $\bar{\zeta}$. Nevertheless, in the following analysis, it is more convenient to express $\bar{\zeta}$ in Fourier space. For a function $f\left(t,\vec{x}\right)$, we define its Fourier transform and inverse Fourier transform as   
	\begin{align}
		\label{Fourier transform f}
		\tilde{f}(\omega,\vec{k})
		&\coloneqq
		\int_{\mathbb{R}} {\D}t \int_{\mathbb{R}^3} {\D}^3 x~
		e^{i \left(\omega t-\vec{k} \cdot \vec{x}\right)} f(t,\vec{x}),
		\\
		\label{inverse Fourier transform f}
		f(t,\vec{x})
		&\coloneqq
		\int_{\mathbb{R}} \frac{{\D}\omega}{2\pi} \int_{\mathbb{R}^3} \frac{{\D}^3 k}{\left(2\pi\right)^3}~
		e^{-i \left(\omega t-\vec{k} \cdot \vec{x}\right)}
		\tilde{f}(\omega,\vec{k}).
	\end{align}
	Therefore, the source in Eq. (\ref{S in Horndeski scalar}) can be expressed in Fourier space as
	\begin{eqnarray}
		\label{S in Horndeski Fourier space}
		\tilde{S}(\omega,\vec{k})
		=
		-q_{s}\gamma m \left(v^2+n_{s}\right) 2\pi \delta\left(\omega-k_{x}v\right).
	\end{eqnarray}
	Here, $k_{x}$ denotes the $x$-component of $\vec{k}$. Similarly, $k_{y}$ and $k_{z}$ appearing below denote the $y$- and $z$-components, respectively. We can then solve for the scalar gravitational radiation $\bar{\zeta}$:
	\begin{eqnarray}
		\label{barzeta in Horndeski Fourier space}
		\tilde{\bar{\zeta}}(\omega,\vec{k})
		=
		-q_{s}\gamma m \left(v^2+n_{s}\right) 
		\frac{2\pi \delta\left(\omega-k_{x}v\right)}
		{c_S^2k^2-\left(\omega+i\epsilon\right)^2},
		\qquad
		\left(\epsilon \rightarrow 0^{+}\right),
	\end{eqnarray}
	where $k^2\coloneqq\vec{k}\cdot\vec{k}=k_{x}^2+k_{y}^2+k_{z}^2$. We introduce the $i\epsilon$-prescription to specify the positions of the poles in the complex plane. This prescription determines the appropriate contour for the inverse Fourier transform and ensures that the resulting solution corresponds to the retarded solution. A different choice of contour would lead to the advanced solution or other possible solutions. The notation $\epsilon \rightarrow 0^{+}$ indicates that the limit is taken as $\epsilon$ approaches zero from the positive side at the end of the calculation.
	
	\subsubsection{Scalar Cherenkov energy-loss rate}
	
	After obtaining the solution for $\bar{\zeta}$, we still need the expression for the energy flux of the scalar gravitational radiation in order to calculate the energy loss rate of the particle. In principle, the total energy flux should be obtained from the full scalar action (\ref{finally action expand of the physical scenario scalar case}). However, we are interested in the outgoing radiation far from the particle. The matter and interaction terms determine how the particle sources the scalar perturbation, as encoded in the retarded solution
	(\ref{barzeta in Horndeski Fourier space}). Away from the particle's trajectory, the radiative scalar mode satisfies the homogeneous wave equation. We therefore calculate the leading outgoing radiative energy flux from $S_{S,\mathrm{red}}^{(2)}$, evaluated using this sourced solution.
	
	The quadratic scalar action determines the effective acoustic geometry in which the scalar perturbation propagates \cite{Sawicki:2024ryt}. Introducing $\mathcal{G}_{S}^{ab}$, which is proportional to the inverse acoustic metric, the action $S_{S,\mathrm{red}}^{(2)}$ can be conveniently rewritten as
	\begin{eqnarray}
		\label{S2S new 2}
		S_{S,\mathrm{red}}^{(2)}
		=
		-\int {\D}^4x~
		\mathcal{G}_{S}^{ab}
		\partial_{a}\zeta\partial_{b}\zeta,
		\qquad
		\mathcal{G}_{S}^{ab}\coloneqq \mathcal{G}_{S}
		\operatorname{diag}(-1,c_{S}^2,c_{S}^2,c_{S}^2).
	\end{eqnarray}
	
	In the high-frequency approximation, $\mathcal{G}_{S}$ and $c_S^2$ can be treated as approximately constant over the radiation time scale.  The quadratic scalar action then possesses an approximate time-translation symmetry. By Noether's theorem, the corresponding scalar energy-momentum tensor is
	\begin{eqnarray}
		\label{tab S}
		t^{ab}_{S}
		\coloneqq
		2\mathcal{G}^{ac}_{S}
		\partial_{c}\zeta\partial^{b}\zeta
		-\eta^{ab}\mathcal{G}^{cd}_{S}
		\partial_{c}\zeta\partial_{d}\zeta.
	\end{eqnarray}
	The source on the right-hand side of Eq. (\ref{Scalar perturbation equation in scalar case simpilfy 3}) is localized along the particle's trajectory. Away from the trajectory, $\bar{\zeta}$ therefore satisfies the homogeneous wave equation on the cosmological background. Moreover, for the point-particle source, the difference between $\zeta$ and $\bar{\zeta}$ in Eq. (\ref{zeta bar}) is a Coulomb-like term given by $\bar{\zeta}-\zeta =\frac{1}{2\mathcal{G}_{T}}\Delta^{-1}\rho =-\frac{\gamma m}{8\pi\mathcal{G}_{T} |\vec{x}-\vec{x}_p(t)|}$. Its derivatives decay as the inverse square of the distance from the particle and therefore do not contribute to the leading radiative energy flux at large distances. Thus, the scalar energy current is approximately conserved in the radiative region,
	\begin{eqnarray}
		\label{scalar energy conservation}
		\partial_0 t_S^{00}+\partial_i t_S^{i0}\simeq0.
	\end{eqnarray}
	From Eq. (\ref{tab S}), the corresponding energy flux is
	\begin{eqnarray}
		\label{tSi0}
		t_S^{i0}
		=
		-2\mathcal{F}_{S}\partial_{i}\zeta\partial_{0}\zeta
		\simeq
		-2\mathcal{F}_{S}\partial_{i}\bar{\zeta}
		\partial_{0}\bar{\zeta}.
	\end{eqnarray}
	
	Integrating Eq. (\ref{scalar energy conservation}) over a source-free volume relates the change in scalar-wave energy to the energy flux through its boundary. In the adiabatic approximation, energy conservation for the total particle-field system implies that the particle's energy loss is balanced by the outgoing radiation, up to subleading changes in the near-field energy. For this purpose, we choose an infinitely long cylindrical surface $\Sigma$ of radius $R$, with its symmetry axis coinciding with the particle's trajectory, namely the $x$-axis, as in Ref. \cite{Dalang:2021sgi}. We then obtain
	\begin{eqnarray}
		\label{dE/dt=int tSi0}
		\frac{{\D}E}{{\D}t}
		\simeq
		-\int_{\Sigma}{\D}^2x~
		\hat{n}_{i}t_S^{i0}(t,\vec{x})
		=
		2\pi R\int_{\mathbb{R}}{\D}x~
		t^S_{y0}(t,x,y=R,z=0).
	\end{eqnarray}
	Here, $\hat{n}_{i}$ denotes the outward normal vector to $\Sigma$. The second equality follows from rotational symmetry about the $x$-axis. Since the particle moves with a constant velocity $v$ along the $+x$-axis, we have
	\begin{eqnarray}
		\label{relationship with t and x}
		\bar{\zeta}\left(t,x,y,z\right)
		=
		\bar{\zeta}\left(t-\frac{x}{v},0,y,z\right),
		\quad
		t^{S}_{i0}\left(t,x,y,z\right)
		=
		t^{S}_{i0}\left(t-\frac{x}{v},0,y,z\right).
	\end{eqnarray}
	This enables us to convert the integration over $x$ in Eq. (\ref{dE/dt=int tSi0}) into an integration over $\tilde{t}\equiv t-x/v$:
	\begin{eqnarray}
		\label{dE/dt=int over t scalar}
		\frac{{\D}E}{{\D}t}
		=
		2\pi R v \int_{\mathbb{R}}{\D}\tilde{t}~
		t^{S}_{y0}\left(\tilde{t},x=0,y=R,z=0\right).
	\end{eqnarray}
	Substituting Eq. (\ref{tSi0}) into Eq. (\ref{dE/dt=int over t scalar}), we obtain
	\begin{eqnarray}
		\label{dE/dt=int over t finally}
		\frac{{\D}E}{{\D}t}
		=
		4\pi R v \mathcal{F}_{S}\int_{\mathbb{R}}{\D}t
		~
		\partial_{0}\bar{\zeta}\partial_{y}\bar{\zeta}.
	\end{eqnarray}
	Here, the quantities appearing in the integrand of Eq. (\ref{dE/dt=int over t finally}) are evaluated at the point $(t,x,y,z)=(\tilde{t},0,R,0)$. It is convenient to convert the time integral in Eq. (\ref{dE/dt=int over t finally}) into a frequency integral by applying a Fourier transform with respect to the time coordinate $\tilde{t}$. Accordingly, for an arbitrary function $f\left(\tilde{t},\vec{x}\right)$, we define its Fourier transform and inverse transform with respect to $\tilde{t}$ as
	\begin{eqnarray}
		\label{Fourier transform and inverse f with t}
		\tilde{f}(\omega,\vec{x})
		\coloneqq
		\int_{\mathbb{R}} {\D}\tilde{t} 
		~
		e^{i \omega \tilde{t}}
		f(\tilde{t},\vec{x}),
		\quad
		f(\tilde{t},\vec{x})
		\coloneqq
		\int_{\mathbb{R}} \frac{{\D}\omega}{2\pi} 
		~
		e^{-i \omega \tilde{t}}
		\tilde{f}(\omega,\vec{x}).
	\end{eqnarray}
	Using Parseval’s theorem, the energy loss rate ${\D}E/{\D}t$ can thus be rewritten in the form
	\begin{eqnarray}
		\label{dE/dt=int over omega}
		\frac{{\D}E}{{\D}t}
		=
		2R v \mathcal{F}_{S}\int_{\mathbb{R}}{\D}\omega
		~
		\widetilde{\partial_{0}\bar{\zeta}}^{*}\left(\omega,\overrightarrow{x_{0}}\right)
		\widetilde{\partial_{y}\bar{\zeta}}\left(\omega,\overrightarrow{x_{0}}\right),
	\end{eqnarray}
	where we have treated $\mathcal{F}_S$ as a constant in the high-frequency approximation. Here, $\overrightarrow{x_{0}}=(0,R,0)$ and the symbol $*$ denotes complex conjugation.
	
	To calculate the energy loss rate ${\D}E/{\D}t$ of the particle, Eq. (\ref{dE/dt=int over omega}) indicates that we need to evaluate $\widetilde{\partial_{a}\bar{\zeta}}\left(\omega,\overrightarrow{x_{0}}\right)$. We first consider the calculation of $\widetilde{\partial_{0}\bar{\zeta}}\left(\omega,\overrightarrow{x_{0}}\right)$:
	\begin{eqnarray}
		\label{partial 0 zeta}
		\widetilde{\partial_{0}\bar{\zeta}}\left(\omega,\overrightarrow{x_{0}}\right)
		=
		-i \omega \hat{\bar{\zeta}}\left(\omega,\overrightarrow{x_{0}}\right)
		=
		-i \omega
		\int_{\mathbb{R}^3} \frac{{\D}^{3}k}{\left(2\pi\right)^3}e^{i\vec{k} \cdot \overrightarrow{x_{0}}}
		\tilde{\bar{\zeta}}\left(\omega,\vec{k}\right).
	\end{eqnarray}
	Substituting solution (\ref{barzeta in Horndeski Fourier space}) into the above equation, we obtain
	\begin{eqnarray}
		\label{partial 0 barzeta 2}
		\widetilde{\partial_{0}\bar{\zeta}}\left(\omega,\overrightarrow{x_{0}}\right)
		=
		i \omega q_{s}\gamma m \left(v^2+n_{s}\right) 
		\int_{\mathbb{R}^3} \frac{{\D}^{3}k}{\left(2\pi\right)^3}e^{i\vec{k} \cdot \overrightarrow{x_{0}}}
		\frac{2\pi \delta\left(\omega-k_{x}v\right)}
		{c_S^2k^2-\left(\omega+i\epsilon\right)^2},
		\qquad
		\left(\epsilon \rightarrow 0^{+}\right).
	\end{eqnarray}
	Introducing polar coordinates in the $(k_y,k_z)$ plane,
	with $k_r\coloneqq\sqrt{k_y^2+k_z^2}$ and
	$\theta\coloneqq\arctan(k_z/k_y)$,
	we can rewrite Eq. (\ref{partial 0 barzeta 2}) as
	\begin{align}
		\label{partial 0 barzeta 3}
		\begin{split}
			\widetilde{\partial_{0}\bar{\zeta}}\left(\omega,\overrightarrow{x_{0}}\right)
			&=
			i \omega q_{s}\gamma m \left(v^2+n_{s}\right) 
			\int_{\mathbb{R}} {\D}k_{x} \delta\left(\omega-k_{x}v\right)
			\\
			&\times
			\int^{2\pi}_{0}\frac{{\D}\theta}{2\pi}e^{i k_{r}R\cos  \theta}
			\int^{\infty}_{0}\frac{{\D}k_{r}k_{r}}{2\pi}\frac{1}{c_{S}^{2}
				\left(k_{r}^{2}+k_{x}^{2}\right)-\left(\omega+i\epsilon\right)^2  }
			\\
			&=
			\frac{i \omega q_{s}\gamma m \left(v^2+n_{s}\right) }{v c_{S}^{2}}
			\int^{\infty}_{0}\frac{{\D}k_{r}k_{r}}{2\pi}
			\frac{J_{0}\left(Rk_{r}\right)}{k_{r}^{2}-s^2\left(\omega+i\epsilon\right)^{2}},
			\qquad
			\left(\epsilon \rightarrow 0^{+}\right).
		\end{split}
	\end{align}
	Here, $s\coloneqq \sqrt{1/c_{S}^{2}-1/v^2}$ and $J_{0}$ denotes the zeroth-order Bessel function of the first kind.  At the observation point $\vec{x}_0=(0,R,0)$, the derivative $\partial_y$ coincides with $\partial_R$, where $\partial_R$ denotes differentiation with respect to $R$. Using the relation $\widetilde{\partial_{y}\bar{\zeta}}\left(\omega,\overrightarrow{x_{0}}\right)=-\frac{1}{i\omega}\frac{{\D}}{{\D}R}\widetilde{\partial_{0}\bar{\zeta}}\left(\omega,\overrightarrow{x_{0}}\right)$, we substitute the above expression into Eq. (\ref{dE/dt=int over omega}) and take the limit $R\to\infty$. The particle’s energy-loss rate is then given by
	\begin{align}
		\label{dE/dt Horndeski scalar}
		\begin{split}
			\frac{{\D}E}{{\D}t}
			&=
			-2\theta(v-c_{S})\mathcal{F}_{S}
			\frac{q_{s}^{2}\gamma^{2}m^{2}\left(v^{2}+n_{s}\right)^{2}}{4\pi v c_{S}^{4}}
			\int^{\Lambda_{\mathrm{UV,S}}}_{\Lambda_{\mathrm{IR,S}}} {\D} \omega\,\omega
			\\
			&=
			-\frac{\theta(v-c_{S}) m^2}{64\pi  c_{S}^2 v \gamma^2 \mathcal{G}_{S}}
			\left[
			Q_{T}
			+\left(2\gamma^2-1\right)Q_{B}
			\right]^2
			\left(
			\Lambda_{\mathrm{UV,S}}^2
			-\Lambda_{\mathrm{IR,S}}^2
			\right).
		\end{split}
	\end{align}
	Here, $\theta(x)$ denotes the Heaviside step function, defined by $\theta(x)=1$ for $x>0$ and $\theta(x)=0$ for $x<0$. The details of this calculation are given in Appendix \ref{app:Classical Calculation of dE/dt}. 
	Notably, Ref.~\cite{Dalang:2021sgi} has already calculated the scalar Cherenkov radiation rate using
	the classical approach for the case
	$G_3=G_5=G_{4,X}=0$. Our result is twice that reported there. This discrepancy arises from an ambiguity in the solution presented in Ref.~\cite{Dalang:2021sgi}, which fails to faithfully represent the radiative solution. This, in turn, leads to an incorrect treatment of the signs of
	the positive- and negative-frequency contributions in Eq.~(45) of that reference.
	
	It is worth emphasizing that a direct evaluation of Eq. (\ref{dE/dt=int over omega}) would formally require integrating over frequencies $\omega$ ranging from $0$ to infinity. However, since the low-frequency contributions of the perturbations are neglected in our approximation, we introduce an infrared cutoff $\Lambda_{\mathrm{\mathrm{IR,S}}}$ and take it as the lower limit of the frequency integral. In addition, we interpret Horndeski theory as a low-energy EFT, whose regime of validity is restricted to energies below an ultraviolet cutoff scale $\Lambda_{\mathrm{UV,S}}$, above which new physics must enter. At frequencies above this cutoff scale, we assume that the underlying UV completion restores Lorentz invariance, such that the propagation speed of scalar gravitational waves asymptotes to the speed of light, namely $c_S \rightarrow 1$ \cite{deRham:2018red}. For simplicity, we assume that this transition occurs rapidly in the vicinity of $\Lambda_{\mathrm{UV,S}}$, so that throughout the high-frequency regime $c_S$ is no smaller than the particle velocity, and we further assume that the UV completion does not introduce additional scalar Cherenkov radiation above the cutoff scale. Under this assumption, the high-frequency modes do not contribute to the particle's energy loss, and the integration range in Eq. (\ref{dE/dt Horndeski scalar}) is restricted to $\Lambda_{\mathrm{IR,S}}<\omega<\Lambda_{\mathrm{UV,S}}$. We note that this constitutes an idealized treatment: the actual rate at which $c_S(\omega)$ approaches unity is model-dependent \cite{deRham:2018red} and could be slower than assumed here. A more gradual transition could leave a residual window with $c_S(\omega)<v$, giving rise to additional Cherenkov losses beyond our estimate. Our result should therefore be regarded as a conservative estimate within the class of UV completions assumed here, rather than as a model-independent exact prediction.
	
	\subsection{Tensor Cherenkov radiation}
	\label{sec: classical tensor}
	We now consider the energy-loss rate of the particle due to tensor gravitational Cherenkov radiation. The calculation for the tensor case follows the same procedure as that for scalar Cherenkov radiation. We therefore provide only a brief summary here and omit the intermediate computational details.

	For tensor Cherenkov radiation, we similarly restrict
	the action (\ref{finally action expand of the physical scenario})
	to the tensor sector:
	\begin{eqnarray}
		\label{finally action expand of the physical scenario tensor case}
		\left.S_{\rm pert}\right|_{\zeta=0}
		=
		S_T^{(2)}
		+S_M^{(0)}
		+S_{\mathrm{int}}^{(T)}
		+S_{\mathrm{self}}^{(M)}.
	\end{eqnarray}
	Varying this action with respect to $\gamma_{ij}$, we obtain, in the high-frequency limit, the field equation
	\begin{eqnarray}
		\label{Tensor perturbation equation in tensor case}
		\mathcal{G}_{T}
		\left(
		\ddot{\gamma}_{ij}
		-\frac{c_{T}^2}{a^2}\Delta\gamma_{ij}
		\right)
		={2 a^{-2}} \delta T^{TT}_{ij}.
	\end{eqnarray}
	Here, $\delta T^{TT}_{ij}$ denotes the transverse-traceless tensor part of $\delta T_{ij}$. For the same reason as in the scalar case, we also set $a=1$ in the following analysis.
	
	Compared with the scalar case, the tensor Cherenkov calculation requires us to explicitly determine the transverse-traceless part $\delta T^{TT}_{ij}$ of the point-particle energy-momentum tensor. It is convenient to work with $\delta T^{TT}_{ij}$ in Fourier space. Using Eq. (\ref{delta Tab}), we then obtain
	\begin{eqnarray}
		\label{delta T^{TT}_{ij}}
		\delta T^{TT}_{ij}
		=
		2\pi \gamma m
		\int \frac{{\D}\omega}{2\pi}
		\int \frac{{\D}^{3}k}{(2\pi)^3}
		e^{i (\vec{k} \cdot \vec{x}-\omega t)}
		\delta(\omega-k_{x}v)
		~\mathcal{Q}_{ij},
	\end{eqnarray}
	where we have defined
	\begin{eqnarray}
		\label{Qij}
		\mathcal{Q}_{ij}
		\coloneqq
		v_{i}v_{j}
		-\frac{1}{2}\delta_{ij}\left(v^2-\frac{(k_x v)^2}{k^2}\right)
		+\frac{k_{i}k_{j}}{2k^2}\left(v^2+\frac{(k_x v)^2}{k^2}\right)
		- \frac{k_{x}v}{k} \left(\frac{k_{j}v_{i} }{k}
		+ \frac{k_{i}v_{j}}{k} \right).
	\end{eqnarray}
	Therefore, the retarded solution for $\gamma_{ij}$ can be written in Fourier space as
	\begin{eqnarray}
		\label{gamma ij solution}
		\tilde{\gamma}_{ij}\left(\omega,\vec{k}\right)
		=\frac{2\gamma m}{\mathcal{G}_{T}}\frac{2\pi\delta(\omega-k_{x}v)}{c^{2}_{T}k^2-(\omega+i \epsilon)^2}\mathcal{Q}_{ij},
		\qquad
		(\epsilon\rightarrow0^{+}).
	\end{eqnarray}
	
	Choosing the same infinitely long cylindrical surface as in the scalar case, the calculation of the tensor-radiation energy-loss rate proceeds in the same way. The only difference is that the relevant energy flux is now given by
	\begin{eqnarray}
		\label{tTi0}
		t_T^{i0}
		=
		-\frac{1}{4}\mathcal{F}_{T}\partial_{i}\gamma^{jk}\partial_{0}\gamma_{jk}.
	\end{eqnarray}
	Accordingly, the same calculation shows that the particle’s energy-loss rate due to tensor gravitational Cherenkov radiation is
	\begin{align}
		\label{dE/dt=int over t tensor}
		\begin{split}
			\frac{{\D}E}{{\D}t}
			&=
			2\pi R v \int_{\mathbb{R}}{\D}\tilde{t}~
			t^{T}_{y0}\left(\tilde{t},x=0,y=R,z=0\right)
			\\
			&=
			\frac{ R v \mathcal{F}_{T}}{4}
			\int_{\mathbb{R}}{\D}\omega~
			\widetilde{\partial_{0}{\gamma}_{ij}}^{*}\left(\omega,\overrightarrow{x_{0}}\right)
			\widetilde{\partial_{y}{\gamma}^{ij}}\left(\omega,\overrightarrow{x_{0}}\right)
			\\
			&=
			-\theta(v-c_{T})\frac{\gamma^2 m^2 \mathcal{F}_{T}}{8\pi v \mathcal{G}_{T}^2}
			\left(1-\frac{v^2}{c_{T}^2}\right)^2
			\int^{\Lambda_{\mathrm{UV,T}}}_{\Lambda_{\mathrm{IR,T}}} {\D} \omega\,\omega.
		\end{split}
	\end{align}
	Here, the second equality follows from Eq. (\ref{tTi0}), while the third equality is obtained by substituting solution (\ref{gamma ij solution}). The UV and IR cutoffs, $\Lambda_{\mathrm{UV,T}}$ and $\Lambda_{\mathrm{IR,T}}$, are introduced for the same reasons as in the scalar-radiation case. The tensor UV cutoff may differ from its scalar counterpart, depending on the validity ranges of the approximations used in the respective radiation calculations. We adopt a common IR cutoff chosen to ensure that the high-frequency approximation is valid in both sectors. This cutoff defines the lower limit of the frequency range considered here and does not imply the absence of radiation at lower frequencies. For $\Lambda_{\mathrm{IR,T}}\ll\Lambda_{\mathrm{UV,T}}$, the tensor energy-loss rate is insensitive to its precise value. Finally, the total energy-loss rate of the particle is given by the sum of the scalar-radiation contribution in Eq. (\ref{dE/dt Horndeski scalar}) and the tensor-radiation contribution in Eq. (\ref{dE/dt=int over t tensor}).
	
	\section{Quantum calculation of Cherenkov radiation}
	\label{sec: QFT}
	
	As shown in Refs. \cite{Elliott:2005va,Kimura:2011qn,Kimura:2016voh} the rate of energy loss of particles due to gravitational Cherenkov radiation can also be calculated using quantum field theory (QFT). In this section, we therefore use this approach to calculate the energy-loss rates due to scalar and tensor gravitational Cherenkov radiation in Horndeski theory. In particular, we will show that, in the point-particle limit and within an EFT framework, the QFT results agree with the classical results obtained in the previous section, thereby demonstrating the consistency of the two approaches. 
	Here, we consider only tree-level (leading-order)
	Feynman diagrams.
	
	\subsection{Scalar Cherenkov radiation}
	\label{sec: QFT scalar}
	
	We begin with the calculation of scalar gravitational Cherenkov radiation, once again taking the action (\ref{finally action expand of the physical scenario scalar case}) as our starting point. 
	In action (\ref{finally action expand of the physical scenario scalar case}), $S_{\mathrm{self}}^{(M)}$ contains only matter
	self-interactions and does not contribute to the
	tree level single-particle emission process considered
	here. It can therefore be neglected in this calculation.
	
	Rewriting the action (\ref{finally action expand of the physical scenario scalar case}) in terms of $\bar{\zeta}$ using the definition (\ref{zeta bar}), neglecting terms involving only the matter field, and applying the conservation law (\ref{conservation equation of matter}) for the free matter field\footnote{Unlike in the classical calculation, here we can apply the conservation law (\ref{conservation equation of matter}) for the free matter field directly at the level of the action. This is because, in the interaction picture adopted here, the matter-field operators evolve according to Eq. (\ref{conservation equation of matter}). Applying this conservation law directly to the interaction terms in the action therefore does not alter the tree-level results considered here.}, we obtain the relevant action in the form
	\begin{eqnarray}
		\label{finally action expand of the physical scenario scalar case QFT}
		\left.S_{\rm pert}\right|_{\gamma_{ij}=0}
		=
		S_{S,\mathrm{red}}^{(2)}[\bar{\zeta}]
		+S_{M}^{(0)}[\Psi_{M}]
		+S_{\mathrm{loc}}[\bar{\zeta},\Psi_{M}]
		+S_{\mathrm{nl}}[\bar{\zeta},\Psi_{M}],
	\end{eqnarray}
	where $S_{S,\mathrm{red}}^{(2)}[\bar{\zeta}]$ is obtained simply by replacing $\zeta$ with $\bar{\zeta}$ in Eq. (\ref{S2S new}). The local and nonlocal interaction terms are denoted by $S_{\mathrm{loc}}$ and $S_{\mathrm{nl}}$, respectively, and are given by 
	\begin{align}
		\label{Sloc}
		S_{\mathrm{loc}}[\bar{\zeta},\Psi_{M}]
		&=
		\frac{1}{2}\int {\D}t {\D}^3x~a^3
		\bar{\zeta}
		\left(
		Q_{T}\delta T
		-Q_{B} \delta\mathcal{B}
		\right),
		\\
		\label{Snl}
		S_{\mathrm{nl}}[\bar{\zeta},\Psi_{M}]
		&=
		\int {\D}t {\D}^3x~a^5
		\frac{\mathcal{G}_{S}}{\mathcal{G}_{T}}
		\Delta^{-1}\dot{\bar{\zeta}} \left[{\left(H+\frac{\dot{\mathcal{G}_{T}}}{\mathcal{G}_{T}}\right)\rho}+H\tau
		\right].
	\end{align}
	Here, the quantities appearing in these expressions retain their definitions given above. The nonlocal interaction $S_{\mathrm{nl}}$ corresponds to the last source term in Eq. (\ref{Scalar perturbation equation in scalar case simpilfy 2}). Under the condition (\ref{Sloc/Snl}) imposed in the classical calculation, we can neglect $S_{\mathrm{nl}}$ in the leading tree-level emission calculation. Varying the remaining action with respect to $\bar{\zeta}$ then yields the classical field equation (\ref{Scalar perturbation equation in scalar case simpilfy 3}) in the high-frequency approximation. This already suggests a possible agreement between the tree-level quantum and classical radiation results.
	
	For the quantum calculation, we choose a minimally coupled real scalar field, $\Psi_M=\chi$. The leading classical point-particle result is independent of the particle species, but quantum rates can depend on the particle type. The action for $\chi$ is given by
	\begin{eqnarray}
		\label{action of the real scalar field}
		S_{M}
		=
		-\frac{1}{2}
		\int {\D}^4 x \sqrt{-g}
		\left(
		g^{ab}\partial_{a}\chi\partial_{b}\chi
		+
		m^2 \chi^2
		\right).
	\end{eqnarray}
	We thus have 
	\begin{eqnarray}
		\label{delta T and delta B of  sigma}
		\delta T
		=
		\dot{\chi}^2
		-a^{-2}(\partial_{i}\chi)^2
		-2m^2\chi^2,
		\quad
		\delta \mathcal{B}
		=
		2\dot{\chi}^2
		-m^2 \chi^2.
	\end{eqnarray}
	To facilitate the calculation, we introduce conformal time, ${\D}\eta={\D}t/a$, and rescale the fields as
	\begin{eqnarray}
		\label{rescale barzeta and chi}
		\zeta_{c}
		\coloneqq
		a\sqrt{2\mathcal{G}_{S}}\bar{\zeta},
		\quad
		\chi_{c}
		\coloneqq
		a\chi.
	\end{eqnarray}
	Further defining 
	\begin{eqnarray}
		\label{defining mathcalH Dchi}
		\mathcal{H}
		\coloneqq
		\frac{a'}{a},
		\quad
		D_{\chi}
		\coloneqq
		\chi_{c}'
		-\mathcal{H}\chi_{c},
		\quad
		g_{T}
		\coloneqq
		\frac{Q_{T}}{2\sqrt{2\mathcal{G}_{S}}},
		\quad
		g_{B}
		\coloneqq
		\frac{Q_{B}}{2\sqrt{2\mathcal{G}_{S}}},
	\end{eqnarray}
	where a prime denotes differentiation with respect to $\eta$ here and below. As we explained above, we can neglect $S_{\mathrm{nl}}$ and rewrite action (\ref{finally action expand of the physical scenario scalar case QFT}) as follows:
	\begin{eqnarray}
		\label{finally action expand of the physical scenario scalar case QFT simplify}
		\left.S_{\rm pert}\right|_{\gamma_{ij}=0}
		\simeq
		S_{S,\mathrm{red}}^{(2)}[\zeta_{c}]
		+S_{M}^{(0)}[\chi_{c}]
		+S_{\mathrm{loc}}[\zeta_{c},\chi_{c}],
	\end{eqnarray}
	where
	\begin{align}
		\label{SS2 simplify}
		S_{S,\mathrm{red}}^{(2)}
		&=
		\frac{1}{2}\int {\D}\eta {\D}^3x
		\left[
		{\zeta_{c}'}^{2}
		-c_{S}^2\left(\partial_{i}\zeta_{c}\right)^2	
		\right],
		\\
		\label{SM0 simplify}
		S_{M}^{(0)}
		&=
		\frac{1}{2}\int {\D}\eta {\D}^3x
		\left[
		\chi_{c}'^2
		-\left(\partial_{i}\chi_{c}\right)^2
		-a^2m^2 \chi_{c}^2
		\right],
		\\
		\label{Sloc simplify}
		S_{\mathrm{loc}}
		&=
		\int {\D}\eta L_{I}
		\coloneqq
		\int {\D}\eta {\D}^3x \frac{\zeta_{c}}{a}
		\left[
		\left(g_T-2g_B\right)D_{\chi}^2
		-g_{T}
		\left(\partial_{i}\chi_{c}\right)^2
		-\left(2g_{T}-g_{B}\right)
		a^2m^2 \chi_{c}^2
		\right].
	\end{align}
	
	We now quantize the fields $\zeta_{c}$ and $\chi_{c}$, which describe scalar gravitons and scalar matter, respectively. We adopt the interaction picture, taking the Hamiltonian corresponding to Eq. (\ref{finally action expand of the physical scenario scalar case QFT simplify}) with $S_{\mathrm{loc}}=0$ as the free Hamiltonian. The interaction Hamiltonian is then $H_I=-L_I$ at leading order, with corrections from the canonical momenta entering only at higher orders. In the adiabatic approximation, the operators $\zeta_c$ and $\chi_c$ then evolve according to 
	\begin{align}
		\label{evolve zetac}
		\hat{\zeta}_{c}(\eta,\vec{x})
		&=
		\frac{1}{\sqrt{V}}
		\sum_{\vec{k}}
		\left[
		\hat{a}_{\vec{k}} f_{k}(\eta) e^{i\vec{k} \cdot \vec{x}}
		+
		\hat{a}^{\dagger}_{\vec{k}} f^{*}_{k}(\eta) e^{-i\vec{k} \cdot \vec{x}}
		\right],
		\\
		\label{evolve chic}
		\hat{\chi}_{c}(\eta,\vec{x})
		&=
		\frac{1}{\sqrt{V}}
		\sum_{\vec{p}}
		\left[
		\hat{b}_{\vec{p}} u_{p}(\eta) e^{i\vec{p} \cdot \vec{x}}
		+
		\hat{b}^{\dagger}_{\vec{p}} u^{*}_{p}(\eta) e^{-i\vec{p} \cdot \vec{x}}
		\right].
	\end{align}
	Here, we use box normalization and then take the limit $V\to\infty$. $\hat{a}^{\dagger}_{\vec{k}}$ and $\hat{b}^{\dagger}_{\vec{p}}$ are the creation operators for a scalar graviton with momentum $\vec{k}$ and a scalar matter particle with momentum $\vec{p}$, respectively. The mode functions $f_{k}$ and $u_{p}$ take the forms
	\begin{eqnarray}
		\label{fk up}
		f_{k}(\eta)
		\approx	
		\frac{\mathrm{exp}[-i\int^{\eta}\omega_{k}\D\eta']}{\sqrt{2\omega_{k}}},
		\quad
		u_{p}(\eta)
		\approx
		\frac{\mathrm{exp}[-i\int^{\eta}\Omega_{p}\D\eta']}{\sqrt{2\Omega_{p}}},
	\end{eqnarray}
	where $\omega_{k} \coloneqq c_S |\vec{k}|$ and $\Omega_{p} \coloneqq \sqrt{|\vec{p}|^2+a^2 m^2}$. These ensure that Eqs. (\ref{evolve zetac}) and (\ref{evolve chic}) satisfy the corresponding free-field operator equations in the high-frequency adiabatic approximation.
	
	To calculate the energy-loss rate due to scalar Cherenkov radiation for a particle with momentum $\vec{p}$, we consider the time evolution of the initial state $|p\rangle_{\chi}= \hat{b}^{\dagger}_{\vec{p}} |0\rangle$. Here, $|0\rangle$ denotes the adiabatic vacuum state and the corresponding density matrix of $|p\rangle_{\chi}$ is given by $\rho_{\mathrm{in}}=|p\rangle_{\chi}\,{}_{\chi}\langle p|$. Once the time evolution of the expectation value $\langle N_{\vec{k}}\rangle$ of the number of scalar gravitons with momentum $\vec{k}$ is known, we can calculate their mean total energy, $\langle E_{\vec{k}}\rangle=\langle N_{\vec{k}}\rangle\hbar\omega_k/a$, and hence the radiated power and the particle’s energy-loss rate. Here, the number operator for scalar gravitons with momentum $\vec{k}$ is defined by $\hat{N}_{\vec{k}}\coloneqq\hat{a}^{\dagger}_{\vec{k}} \hat{a}_{\vec{k}} $. To this end, we use the Schwinger-Keldysh expression (``in-in'' formalism) \cite{Weinberg:2005vy} to calculate the time evolution of $\langle N_{\vec{k}}\rangle$. At leading nonvanishing order in
	$H_I$,
	\begin{eqnarray}
		\label{Nk of Schwinger–Keldysh expression}
		\langle N_{\vec{k}}\rangle(\eta)
		=
		i^2
		\int^{\eta}_{\eta_{\mathrm{in}}}{\D}\eta_{2}
		\int^{\eta_{2}}_{\eta_{\mathrm{in}}}{\D}\eta_{1}
		\mathrm{Tr}\{
		\rho_{\mathrm{in}}
		[
		\hat{H}_{I}(\eta_{1}),
		[\hat{H}_{I}(\eta_{2}),\hat{N}_{\vec{k}}]
		]
		\}.
	\end{eqnarray}
	The leading-order contribution comes from the single-vertex tree
	diagram $\chi_c\rightarrow\chi_c+\zeta_c$. This diagram describes a scalar matter particle with momentum $\vec{p}$ emitting a scalar graviton with momentum $\vec{k}$ and transitioning to a final scalar matter particle with momentum $\vec{p}_f=\vec{p}-\vec{k}$. At this order, Eq. (\ref{Nk of Schwinger–Keldysh expression}) reduces to
	\begin{eqnarray}
		\label{Nk of Schwinger–Keldysh expression leading order}
		\langle N_{\vec{k}}\rangle(\eta)
		=
		\frac{1}{V}
		\left|
		\int^{\eta}_{\eta_{\mathrm{in}}} {\D}\eta_{1}
		\frac{2\mathcal{C}^{\mathrm{loc}}_{if}(\eta_{1})}{a(\eta_{1})}
		f_{k}^{*}u_{p_{f}}^{*}u_{p}
		\right|^2,
	\end{eqnarray}
	where
	\begin{eqnarray}
		\label{Clocij}
		\mathcal{C}^{\mathrm{loc}}_{if}
		\coloneqq
		(g_{T}-2g_{B})\Omega_{p}\Omega_{p_f}
		-g_{T}\vec{p}\cdot\vec{p}_{f}
		-(2g_{T}-g_{B})a^2m^2.
	\end{eqnarray}

	The product of the mode functions contributes a phase
	$\mathrm{exp}[i\int^{\eta_1}
	(\Omega_{p_f}+\omega_k-\Omega_p)\D\eta']$
	to the integrand in
	Eq. (\ref{Nk of Schwinger–Keldysh expression leading order}).
	For the same time interval $T$ introduced in the
	classical calculation, which in conformal time is
	$T\coloneqq\int_{\eta_{\mathrm{in}}}^{\eta}
	\D\eta' a(\eta')$, the background quantities vary negligibly. Thus, apart from this rapidly varying exponential
	factor, all other quantities in the integrand vary negligibly over the timescale considered and can be
	treated as constants and taken outside the integral. We can then simplify Eq. (\ref{Nk of Schwinger–Keldysh expression leading order})
	using the asymptotic relation
	\begin{eqnarray}
		\label{asymptotic relation delta}
		\left|
		\int^{\eta}_{\eta_{\mathrm{in}}}\D\eta
		e^{i(\Omega_{p_f}+\omega_k-\Omega_p)\eta}
		\right|^2
		\sim
		\frac{2\pi T}{a}
		\delta(\Omega_p-\Omega_{p_f}-\omega_k)
	\end{eqnarray}
	for a sufficiently long interval within the adiabatic approximation\footnote{We further assume that the accumulated phase correction due to the background evolution is negligible over the time interval considered.}. Dividing the resulting expression by $T$ then gives the production rate of scalar gravitons with momentum $\vec{k}$. Summing over all possible final scalar-graviton states, we obtain the total graviton production rate $\dot{N_{S}}$ and the radiated power $\dot{E_{S}}$:
	\begin{align}
		\label{dot NS}
		\dot{N_{S}}
		&=
		\frac{\pi}{a^3}
		\int \frac{{\D}^3k}{(2\pi)^3}
		\frac{\left|\mathcal{C}^{\mathrm{loc}}_{if}\right|^2}{\omega_{k}\Omega_{p}\Omega_{p_f}}
		\delta
		\left(
		\Omega_{p}
		-\Omega_{p_f}
		-c_{S}|\vec{k}|
		\right),
		\\
		\label{dot ES}
		\dot{E_{S}}
		&=
		\frac{\pi}{a^4}
		\int \frac{{\D}^3k}{(2\pi)^3}
		\frac{\left|\mathcal{C}^{\mathrm{loc}}_{if}\right|^2}{\Omega_{p}\Omega_{p_f}}
		\delta
		\left(
		\Omega_{p}
		-\Omega_{p_f}
		-c_{S}|\vec{k}|
		\right).
	\end{align}
	Therefore, in the adiabatic approximation, the energy-loss rate of the scalar matter particle is given by  ${\D}E/{\D}t=-\dot{E_{S}}$.
	
	We can further evaluate Eq. (\ref{dot ES}) using the energy-conservation relation imposed by the delta function. Denoting the angle between the initial matter particle’s momentum and the emitted graviton’s momentum by $\theta$ and defining $\mu\coloneqq \cos{\theta}=\frac{\vec{p}\cdot\vec{k}}{|\vec{p}|\cdot|\vec{k}|}$, we can rewrite the delta function as
	\begin{eqnarray}
		\label{rewrite delta function}
		\delta
		\left(
		\Omega_{p}
		-\Omega_{p_f}
		-c_{S}|\vec{k}|
		\right)
		=
		\frac{\Omega_{p_f}}{|\vec{p}||\vec{k}|}
		\delta(\mu-\mu_{*}),
	\end{eqnarray}
	where 
	\begin{eqnarray}
		\label{mu star and v}
		\mu_{*}
		\coloneqq
		\frac{c_S}{v}+\frac{1-c_S^2}{2|\vec{p}|}|\vec{k}|,
		\quad
		v
		\coloneqq
		\frac{|\vec{p}|}{\Omega_{p}}.
	\end{eqnarray}
	Here, $v$ is the group velocity of the matter particle. Equation (\ref{rewrite delta function}) determines the emission angle $\theta$ for a scalar graviton with momentum magnitude $|\vec{k}|$. For $0<c_S<1$, as assumed here, $\theta$ decreases as $|\vec{k}|$ increases. Since $\cos\theta\leq 1$, this further implies a kinematic upper bound on the momentum magnitude of the emitted graviton,
	\begin{equation}
		\label{k kin}
		k_{\mathrm{kin}}
		= \frac{2|\vec{p}|}{1-c_S^2}
		\left(1-\frac{c_S}{v}\right).
	\end{equation}
	It follows that scalar gravitational Cherenkov radiation is possible only if $v>c_S$. Throughout this section so far, $\Omega_p$, $\omega_k$, $\vec{k}$, $\vec{p}$ denote coordinate frequencies and momenta in the chosen conformal coordinates. To express $\dot{E}_S$ entirely in terms of physical quantities, we need to replace all coordinate quantities in Eq. (\ref{dot ES}) with their physical counterparts using the appropriate conversion relations. The resulting expression is expected to have no explicit dependence on $a$. Alternatively and equivalently, we can choose coordinates such that $a\simeq1$ over the time interval $T$, yielding the same expression without introducing new notation for the physical frequencies and momenta. For notational simplicity, we adopt the latter approach in this section and set $a=1$ henceforth. With the above considerations, evaluating the integral in Eq. (\ref{dot ES}) in spherical coordinates finally yields\footnote{Particular care is needed when $v\simeq c_S$, as Eq. (\ref{dE/dt scalar QFT}) is no longer accurate in this regime. To see this, note that $|\vec{p}|$ considered here is large, so when $v \simeq c_S$, we have $\mu_*\simeq1$ for most modes with $|\vec{k}|\ll |\vec{p}|$. In deriving Eq. (\ref{dE/dt scalar QFT}), the integral in Eq. (\ref{dot ES}) is in fact of the form shown above with $\int^{1}_{-1}\D\mu (\ldots) \delta(\mu-\mu_{*})$, where $(\ldots)$ denotes the other variables. Thus, in this case, the support of the delta function lies very close to the integration boundary. In the physical setting considered here, $T$ is large but finite and remains shorter than the Hubble time. Strictly speaking, therefore, the squared time integral in Eq. (\ref{asymptotic relation delta}) yields a sinc-squared function of $\mu$, rather than a delta function, with a central peak of finite width. Thus, as $v\to c_S$, part of the central peak of the sinc-squared function may lie outside the integration range in $\mu$, making the approximation in Eq. (\ref{asymptotic relation delta}) unreliable in this regime. However, since the gravitational Cherenkov radiation rate is very small as $v\simeq c_S$, this regime generally does not yield meaningful constraints on the parameter space.}
	\begin{eqnarray}
		\label{dE/dt scalar QFT}
		\frac{{\D}E}{{\D}t}
		=
		-\dot{E_S}
		=
		-\frac{\theta(v-c_S)}{4\pi\Omega_{p}|\vec{p}|}
		\int^{k_{\mathrm{max}}}_{k_{\mathrm{IR,S}}}
		{\D}k\,k |\mathcal{C}^{\mathrm{loc}}_{if}(k)|^2,
	\end{eqnarray}
	where
	\begin{eqnarray}
		\label{Clocij new}
		\mathcal{C}^{\mathrm{loc}}_{if}(k)
		=\frac{g_T}{2} \left(1-c_S^2\right)k^2
		+2g_B \left(c_S k \Omega_{p}-|\vec{p}|^2\right)
		-\left(g_T+g_B\right)m^2.
	\end{eqnarray}
	Here and in the following, we assume that the IR cutoff $k_{\rm IR}$ is always smaller than $k_{\rm max}$. Since we work within an EFT, we also introduce an UV cutoff $k_{\mathrm{UV,S}}$. Their relations to $\Lambda_{\mathrm{IR,S}}$ and $\Lambda_{\mathrm{UV,S}}$ in Eq. (\ref{dE/dt Horndeski scalar}) are given by $\Lambda_{\mathrm{IR,S/UV,S}}=c_{S}k_{\mathrm{IR,S/UV,S}}$, and $k_{\mathrm{IR,S}} \ll k_{\mathrm{UV,S}}$. For a fundamental theory, Eq. (\ref{k kin}) sets the upper integration limit in Eq. (\ref{dE/dt scalar QFT}), giving $k_{\mathrm{max}}=k_{\mathrm{kin}}$. For an EFT, we further restrict the integral to the theory’s validity scale $\Lambda_{\mathrm{UV},S}$, as discussed in the preceding classical calculation. The upper limit is then
	\begin{eqnarray}
		\label{k max}
		k_{\mathrm{max}}
		=
		\mathrm{min}
		\left\{
		k_{\mathrm{kin}},
		k_{\mathrm{UV,S}}
		\right\}.
	\end{eqnarray}
	
	\subsection{The point-particle limit of scalar radiation}
	\label{sec: QFT point-particle}
	Equation (\ref{dE/dt scalar QFT}) gives the particle’s leading-order energy-loss rate obtained using QFT method. We now consider the point-particle limit of the scalar matter field and recover the classical result in Eq. (\ref{dE/dt Horndeski scalar}), thereby establishing consistency between the two approaches.
	
	To approximate the matter field as a point-particle, we need to consider a wave-packet description of its wave function. With this in mind, for the wave packet to have a well-defined momentum, we require $|\Delta\vec{p}|\ll|\vec{p}|$ and $k_{\mathrm{UV,S}}|\Delta\vec{x}|\ll1$. The latter ensures that gravitational waves within the allowed radiation spectrum cannot resolve the packet’s spatial width. The Heisenberg uncertainty relation then gives 
	\begin{eqnarray}
		\label{Heisenberg uncertainty relation}
		\frac{\hbar}{|\vec{p}|}\ll
		\frac{\hbar}{|\Delta \vec{p}|}
		\sim
		|\Delta \vec{x}|
		\ll
		\frac{1}{k_{\mathrm{UV,S}}}
		\quad\Rightarrow\quad
		\frac{\hbar k_{\mathrm{UV,S}}}{|\vec{p}|}\ll1.
	\end{eqnarray}
	This condition also ensures that the recoil, namely the change in the particle's momentum due to graviton
	emission, $|\vec{p}-\vec{p}_f|=\hbar k$, is small compared with $|\vec{p}|$. Although $\hbar$ is a fundamental constant, we may formally treat it as a parameter and take it to be progressively smaller. This allows us to construct wave packets that increasingly approximate a classical point-particle, reaching the point-particle limit as $\hbar\to0$. This is a formal mathematical limit, but it provides a convenient way to identify which quantities become irrelevant when the particle can be treated as pointlike. The significance of this limit can be understood from two perspectives. First, as $\hbar$ decreases, the position and momentum of the wave packet can be simultaneously specified with increasing precision, so that it increasingly approximates a classical point-particle. Second, $\hbar\to0$ corresponds to the WKB limit of the wave packet, in which the matter particle follows its classical trajectory.
	
	Let us examine the effect of the limit $\hbar\to0$ on Eq. (\ref{dE/dt scalar QFT}). Restoring $\hbar$ in $\mathcal{C}^{\mathrm{loc}}_{if}(k)$
	using dimensional analysis, we find that
	\begin{eqnarray}
		\label{Clocij new hbar}
		\mathcal{C}^{\mathrm{loc}}_{if}(k)
		=
		\frac{g_T}{2}
		\left(
		1-c_S^2
		\right)\hbar^2k^2
		+2g_B
		\left(
		c_S \hbar k \Omega_{p}-|\vec{p}|^2
		\right)
		-\left(g_T+g_B\right)m^2.
	\end{eqnarray}
	Thus, in the semiclassical limit $\hbar\to 0$, we have $\mathcal{C}^{\mathrm{loc}}_{if}(k)\to \mathcal{C}^{\mathrm{loc}}_{if}(0)$. To ensure that this limit is well defined and to highlight the relevant observables, we hold the matter particle's momentum $\vec{p}$ and the radiation momentum $\vec{k}$ fixed as we take the limit\footnote{The limiting prescription requires some clarification regarding the UV cutoff energy, $E_{\mathrm{UV,S}}=c_S\hbar k_{\mathrm{UV,S}}$. Since the formal limit is introduced solely to isolate the point-particle structure of the matter field, it should leave the theory's UV scales unchanged, as these are independent of the particular matter field under consideration. We therefore hold both $E_{\mathrm{UV,S}}$ and $k_{\mathrm{UV,S}}$ fixed, applying the formal $\hbar\to0$ limit only to the matter wave packet and recoil terms, not to the UV cutoff relation.}. An equivalent perspective is to treat the matter contribution to $S_{\mathrm{loc}}$ in the action (\ref{finally action expand of the physical scenario scalar case QFT}) as a classical point-particle source, with $\delta T_{ab}$ prescribed by Eq. (\ref{delta Tab}). Quantizing only the scalar graviton then yields an interaction vertex proportional to $\mathcal{C}^{\mathrm{loc}}_{if}(0)$. Another requirement of the point-particle limit $\hbar\to 0$ is that we set $k_{\mathrm{max}}=k_{\mathrm{UV,S}}$. To see this, we use the condition $\hbar k_{\mathrm{UV,S}}/|\vec{p}|\ll1$ in Eq.~\eqref{Heisenberg uncertainty relation} and the expression for $k_{\mathrm{kin}}$ in Eq.~(\ref{k kin}) to obtain
	\begin{equation}
		\label{k UVS/k kin}
		\frac{k_{\mathrm{UV,S}}}{k_{\mathrm{kin}}}
		= 
		\frac{\hbar k_{\mathrm{UV,S}}}{|\vec{p}|}
		\frac{1-c_S^2}{2}
		\frac{v}{v-c_S}
		\ll
		\frac{1-c_S^2}{2}
		\frac{v}{v-c_S}.
	\end{equation}
	Thus, provided that $v$ and $c_S$ keep the right-hand side of Eq. (\ref{k UVS/k kin}) from becoming too large, we can approximate $k_{\mathrm{max}}=k_{\mathrm{UV,S}}$. In particular, as $\hbar$ decreases, the condition ${k_{\mathrm{UV,S}}}/{k_{\mathrm{kin}}}\ll1$ becomes increasingly easy to satisfy. This can also be understood from the radiation equation for a classical point-particle source. The Fourier spectrum of the source (\ref{delta Tab}) extends over all momenta. Equation (\ref{Scalar perturbation equation in scalar case simpilfy 3}) therefore indicates that it can emit scalar gravitons with arbitrarily large wave vectors.
	
	Combining these two requirements, the radiation rate of the scalar matter source in Eq. (\ref{dE/dt scalar QFT}) can be approximated as
	\begin{align}
		\label{dE/dt scalar QFT point-particle limit}
		\begin{split}
			\frac{{\D}E}{{\D}t}
			&\approx
			-\frac{\theta(v-c_S)}{4\pi\Omega_{p}|\vec{p}|}
			|\mathcal{C}^{\mathrm{loc}}_{if}(0)|^2
			\int^{k_{\mathrm{UV,S}}}_{k_{\mathrm{IR,S}}}
			{\D}k\,k 
			\\
			&=
			-\frac{\theta(v-c_{S}) m^2}{64\pi  c_{S}^2 v \gamma^2 \mathcal{G}_{S}}
			\left[
			Q_{T}
			+\left(2\gamma^2-1\right)Q_{B}
			\right]^2
			\left(
			\Lambda_{\mathrm{UV,S}}^2
			-\Lambda_{\mathrm{IR,S}}^2
			\right).
		\end{split}
	\end{align}
	This is precisely the classical result given in Eq. (\ref{dE/dt Horndeski scalar}). We emphasize that the matter field is intrinsically quantum and that the limit $\hbar\to0$ is formal. Thus, the actual implication of the above argument is that the matter field can be approximated as a classical point-particle only when the conditions $|\mathcal{C}^{\mathrm{loc}}_{if}(k)-\mathcal{C}^{\mathrm{loc}}_{if}(0)|/|\mathcal{C}^{\mathrm{loc}}_{if}(0)|\ll 1$ and ${k_{\mathrm{UV,S}}}/{k_{\mathrm{kin}}}\ll1$ are satisfied.
	
	\subsection{Tensor Cherenkov radiation}
	\label{sec: QFT tensor}
	We now use QFT to calculate the particle’s energy-loss rate due to tensor Cherenkov radiation. The relevant action is now given by Eq. (\ref{finally action expand of the physical scenario tensor case}). As before, we neglect $S^{(M)}_{\mathrm{self}}$ and take the matter field to be the scalar field $\chi$, with its action given by (\ref{action of the real scalar field}). The calculation for tensor Cherenkov radiation proceeds exactly as in the scalar case, except that we now quantize the tensor perturbation $\gamma_{ij}$ instead of the scalar perturbation $\zeta$. 
	
	Following the same procedure as in the scalar case, we rescale the fields $\gamma_{ij}$ and $\chi$ as
	\begin{eqnarray}
		\label{rescale gamma and chi}
		w_{ij}
		\coloneqq
		a\sqrt{\frac{\mathcal{G}_{T}}{2}}\gamma_{ij},
		\quad
		\chi_{c}
		\coloneqq
		a\chi.
	\end{eqnarray}
	In terms of these rescaled fields, the interaction Hamiltonian $H_{I}$ in the interaction picture takes the form
	\begin{eqnarray}
		\label{HI tensor case}
		H_{I}
		=
		-\frac{g_{\gamma}}{a}
		\int \D^3x~
		w^{ij} \partial_{i}\chi_{c}\partial_{j}\chi_{c},
	\end{eqnarray}
	where $g_{\gamma}\coloneqq 1/\sqrt{2\mathcal{G}_{T}}$. Accordingly, in the adiabatic approximation, the tensor-field operator $\hat{w}_{ij}$ evolves according to
	\begin{eqnarray}
		\label{evolve wij}
		\hat{w}_{ij}(\eta,\vec{x})
		=
		\frac{1}{\sqrt{V}}\sum_{\lambda,\vec{k}}
		\left[
		e^{(\lambda)}_{ij}(\vec{k})
		\hat{c}_{\lambda,\vec{k}}
		h_{k}
		e^{i\vec{k}\cdot\vec{x}}
		+
		e^{(\lambda)*}_{ij}(\vec{k})
		\hat{c}^{\dagger}_{\lambda,\vec{k}}
		h_{k}^{*}
		e^{-i\vec{k}\cdot\vec{x}}
		\right].
	\end{eqnarray}
	Here, $	h_k \approx \mathrm{exp}[-i\int^{\eta}c_{T}k \D\eta']/\sqrt{2c_{T}k}$, and $\lambda\in\{+,\times\}$. The polarization tensors $e^{(+)}_{ij}$ and $e^{(\times)}_{ij}$ form a basis corresponding to the $+$ and $\times$ modes of gravitational waves, respectively. $\hat{c}^{\dagger}_{\lambda,\vec{k}}$ is the creation operator for a tensor graviton with momentum $\vec{k}$. They satisfy
	\begin{eqnarray}
		\label{e+ ex}
		e^{(\lambda)*}_{ij}=e^{(\lambda)}_{ij},
		\quad
		e^{(\lambda)}_{ij}=	e^{(\lambda)}_{ji},
		\quad
		k^{i}e^{(\lambda)}_{ij}=0,
		\quad
		e^{(\lambda)i}_{\quad i}=0,
		\quad
		e^{ij}_{(\lambda)}e^{(\lambda')}_{ij}
		=2\delta_{\lambda\lambda'}.
	\end{eqnarray}
	The scalar matter-field operator $\hat{\chi}_{c}$ continues to evolve according to Eq. (\ref{evolve chic}).
	
	Using the Schwinger-Keldysh expression, the time evolution of the expected number $N_{\lambda,\vec{k}}$ of tensor gravitons with momentum $\vec{k}$ and polarization $\lambda$ emitted by a matter particle in the initial state $|p\rangle_{\chi}=\hat{b}^{\dagger}_{\vec{p}} |0\rangle$ is then given by
	\begin{eqnarray}
		\label{Nlambdak of Schwinger–Keldysh expression leading order tensor case}
		\langle N_{\lambda,\vec{k}}\rangle(\eta)
		=
		\frac{1}{V}
		\left|
		\int^{\eta}_{\eta_{\mathrm{in}}} \D\eta_{1}
		\frac{2\mathcal{C}^{(\lambda)}_{if}(\eta_{1})}{a(\eta_{1})}
		h_{k}^{*}u_{p_{f}}^{*}u_{p}
		\right|^2,
	\end{eqnarray}
	where
	\begin{eqnarray}
		\label{Clambdaij}
		\mathcal{C}^{(\lambda)}_{if}
		\coloneqq
		g_{\gamma}e^{(\lambda)*}_{ij}p^{i}(p_f)^j=g_{\gamma}e^{(\lambda)*}_{ij}p^{i}p^{j}.
	\end{eqnarray}
	Here, $\vec{p_f}$ is the particle’s momentum after emitting a tensor graviton with momentum $\vec{k}$, satisfying $\vec{p_f}=\vec{p}-\vec{k}$.  We thus obtain the matter particle’s energy-loss rate as 
	\begin{eqnarray}
		\label{dE/dt=-dot ES tensor case}
		\frac{{\D}E}{{\D}t}
		=
		-\frac{\pi}{a^4}
		\sum_{\lambda}
		\int \frac{{\D}^3k}{(2\pi)^3}
		\frac{\left|\mathcal{C}^{(\lambda)}_{if}\right|^2}{\Omega_{p}\Omega_{p_f}}
		\delta
		\left(
		\Omega_{p}
		-\Omega_{p_f}
		-c_{T}|\vec{k}|
		\right).
	\end{eqnarray}
	The above expression can be simplified by treating the delta function in the same way as in the scalar radiation case. The only difference is that, for tensor radiation, $\mu_*$ and $k_{\mathrm{kin}}$ are now defined by 
	\begin{eqnarray}
		\label{mu star and kkin in tesor case}
		\mu_{*}(|\vec{k}|)
		\coloneqq
		\frac{c_T}{v}+\frac{1-c_T^2}{2|\vec{p}|}|\vec{k}|,
		\quad
		k_{\mathrm{kin}}
		\coloneqq
		\frac{2|\vec{p}|}{1-c_T^2}
		\left(1-\frac{c_T}{v}\right),
		\quad
		v
		\coloneqq
		\frac{|\vec{p}|}{\Omega_{p}}.
	\end{eqnarray}
	We thus finally obtain
	\begin{eqnarray}
		\label{dE/dt tensor QFT}
		\frac{{\D}E}{{\D}t}
		=
		-\theta(v-c_T)
		\frac{g_{\gamma}^2|\vec{p}|^3}{4\pi \Omega_{p}}
		\int^{k_{\mathrm{max}}}_{k_{\mathrm{IR,T}}}
		{\D}k\,k 
		\left[
		1-\mu_{*}^2(k)
		\right]^2,
	\end{eqnarray}
	where $k_{\mathrm{max}}\coloneqq\mathrm{min}\left\{k_{\mathrm{kin}}, k_{\mathrm{UV,T}}\right\}$. 
	
	In the point-particle limit, we take $\hbar\to0$ and adopt a wave-packet description, so that $\mu_{*}(k)\to\mu_{*}(0)=c_{T}/v$ and $k_{\mathrm{max}}=k_{\mathrm{UV,T}}$. Equation (\ref{dE/dt tensor QFT}) then reduces to
	\begin{equation}
		\label{dE/dt tensor QFT point-particle limit}
		\begin{split}
			\frac{{\D}E}{{\D}t}
			&\approx
			-\theta(v-c_T)
			\frac{g_{\gamma}^2|\vec{p}|^3}{4\pi \Omega_{p}}
			\left(1-\frac{c_T^2}{v^2}\right)^2
			\int^{k_{\mathrm{UV,T}}}_{k_{\mathrm{IR,T}}}
			{\D}k\,k 
			\\&=
			-\theta(v-c_{T})\frac{\gamma^2 m^2 \mathcal{F}_{T}}{8\pi v \mathcal{G}_{T}^2}
			\left(1-\frac{v^2}{c_{T}^2}\right)^2
			\int^{\Lambda_{\mathrm{UV,T}}}_{\Lambda_{\mathrm{IR,T}}} \D\omega\,\omega.
		\end{split}
	\end{equation}
	Here, $\Lambda_{\mathrm{IR,T/UV,T}}=c_{T}k_{\mathrm{IR,T/UV,T}}$, and $k_{\mathrm{IR,T}} \ll k_{\mathrm{UV,T}}$. This is precisely the classical result given in Eq. (\ref{dE/dt=int over t tensor}).
	
	\section{Cosmological backgrounds with matter sources}
	\label{sec: matter}
	So far, our analysis has been restricted to cosmological backgrounds sourced solely by the background scalar field. However, the real Universe contains matter, motivating us to extend our analysis to include an additional perfect-fluid component. We describe perfect-fluid matter by introducing an additional shift-symmetric k-essence field $\sigma_{m}$ \cite{Kobayashi:2019hrl}:
	\begin{eqnarray}
		\label{Sfluid}
		S_{\mathrm{fluid}}
		=
		\int {\D}^4 x \sqrt{-g} P(Y),
		\quad
		Y
		\coloneqq
		-\frac{1}{2}g^{ab}\partial_{a}\sigma_{m}\partial_{b}\sigma_{m}.
	\end{eqnarray}	
	The energy-momentum tensor of this fluid is then given by
	\begin{eqnarray}
		\label{energy–momentum tensor of the fluid}
		T^{\mathrm{(fluid)}}_{ab}
		=
		P_{Y}\partial_{a}\sigma_{m}\partial_{b}\sigma_{m}
		+Pg_{ab}.
	\end{eqnarray}	
	Here, $P_Y$ denotes the derivative of $P$ with respect to $Y$. Comparing the above expression with the energy-momentum tensor of a perfect fluid, we identify the fluid four-velocity $u_{a}$, energy density $\rho_{m}$, and pressure $p_{m}$, respectively, as $u_{a}\coloneqq -\partial_{a}\sigma_{m}/\sqrt{2Y}, \rho_{m}\coloneqq 2YP_{Y}-P, p_{m}\coloneqq P$.
	
	We decompose $\sigma_{m}$ into a background field and a perturbation: $\sigma_{m}=\bar{\sigma}_{m}+\delta\sigma_{m}$, with the background field $\bar{\sigma}_{m}$ providing an additional source driving cosmic evolution. Conservation of the background energy-momentum tensor implies that the background fluid field satisfies
	\begin{eqnarray}
		\label{background fluid field eqyation}
		\ddot{\bar{\sigma}}_{m}+3c_{m}^2H\dot{\bar{\sigma}}_{m}=0,
	\end{eqnarray}	
	where the squared sound speed $c_{m}$ is given by
	\begin{eqnarray}
		\label{cm}
		c_{m}^2\coloneqq\frac{P_{Y}}{P_{Y}+2YP_{YY}}.
	\end{eqnarray}
	Here, $P_{YY}$ denotes the second derivative of $P$ with respect to $Y$. Since $\delta\sigma_{m}$ is a scalar perturbation, the addition of a perfect fluid is expected to leave all expressions derived above for tensor gravitational Cherenkov radiation unchanged. Scalar gravitational Cherenkov radiation, however, requires further consideration.
	
	The contribution of the perfect-fluid sector to the perturbation dynamics is encoded in its second-order perturbation action $S^{(2)}_{\mathrm{fluid}}$. In the unitary gauge adopted here and using the form given in Eq. (\ref{ds}), this action can be written as \cite{Kobayashi:2019hrl} 
	\begin{align}
		\label{S2 fluid}
		\begin{split}
			S^{(2)}_{\mathrm{fluid}}
			&=
			\int \D t \D^3x~a^3 \frac{P_{Y}}{c_{m}^2}
			\Big[
			Y\alpha^2
			-\dot{\bar{\sigma}}_{m}\left(\alpha-3c_m^2\zeta\right)\delta\dot{\sigma}_{m}
			\\
			&+
			c_m^2\dot{\bar{\sigma}}_{m}\frac{\Delta \beta}{a^2}\delta\sigma_{m}
			+\frac{1}{2}\left(\delta\dot{\sigma}_{m}\right)^2
			-\frac{c_{m}^2}{2a^2}\left(\partial_{i}\delta\sigma_{m}\right)^2
			\Big].
		\end{split}
	\end{align}
	Henceforth, all relevant quantities are evaluated at their background values unless explicitly identified as perturbations. To recast the above expression in a more useful form, we introduce the change of variables 
	\begin{eqnarray}
		\label{u sigma}
		u_{\sigma}\coloneqq \delta\sigma_{m}/\dot{\bar{\sigma}}_{m}
	\end{eqnarray}
	and define $D_{t}u_{\sigma} \coloneqq \dot{u}_{\sigma}-3Hc_{m}^2u_{\sigma}$. Then, using the background equation (\ref{background fluid field eqyation}), we obtain $\delta\dot{\sigma}_{m}=\dot{\bar{\sigma}}_{m}D_{t}u_{\sigma}$. Defining
	\begin{eqnarray}
		\label{W and C}
		\mathcal{W}_{m}
		\coloneqq
		\rho_{m}+p_{m},
	\end{eqnarray}
	we can further rewrite $S^{(2)}_{\mathrm{fluid}}$ as
	\begin{eqnarray}
		\label{S2 fluid new}
		S^{(2)}_{\mathrm{fluid}}
		=
		\int \D t \D^3x~a^3
		\mathcal{W}_{m} \Big[ \frac{(\alpha-D_{t}u_{\sigma})^2}{2c_{m}^2}
		+3\zeta D_{t}u_{\sigma}
		+\frac{1}{a^2}u_{\sigma}\Delta\beta
		-\frac{1}{2a^2}(\partial_{i}u_{\sigma})^2
		\Big].
	\end{eqnarray}
	Including the cosmological fluid, the perturbative action for the scalar sector becomes
	\begin{eqnarray}
		\label{action expand with matter}
		S_{\rm pert}
		=
		S_{S}^{(2)}
		+S_{M}^{(0)}
		+S_{M}^{(1)}
		+S^{(2)}_{\mathrm{fluid}}.
	\end{eqnarray}
	Here, $S_{S}^{(2)}$ and $S_{M}^{(1)}$ take the forms given in Eqs. (\ref{S2S}) and (\ref{SM1 expand}), respectively, with the tensor perturbation set to zero, $\gamma_{ij}=0$.
	
	Varying the action \eqref{action expand with matter} with respect to $\alpha$ and $\beta$, respectively, we find the contribution of matter sector to Eqs. \eqref{alpha} and \eqref{beta} which after solving give
	\begin{align}
		\label{alpha with matter}
		\alpha
		&=
		A\dot{\zeta}
		-\frac{a^2}{2\Theta}\Delta^{-1}\partial_{i}j^{i}
		+\frac{\mathcal{W}_{m}}{2\Theta}u_{\sigma},
		\\
		\label{beta with matter}
		\begin{split}
			\beta
			&=
			-A\zeta
			+a^2\left(B+\frac{\mathcal{Z}_{m}}{\mathcal{G}_{T}}\right)\Delta^{-1}\dot{\zeta}
			-\frac{a^2\mathcal{C}_{m}}{\Theta}\Delta^{-1}D_{t}u_{\sigma}
			+\frac{a^2(\Sigma+\mathcal{C}_{m})\mathcal{W}_{m}}{2\Theta^2}\Delta^{-1}u_{\sigma}
			\\
			&-
			\frac{a^2}{2\Theta}\Delta^{-1}\rho
			-\frac{(\Sigma+\mathcal{C}_{m}) a^4}{2\Theta^{2}}\Delta^{-2}\partial_{i}j^{i}.
		\end{split}
	\end{align}
	Here, we have defined
	\begin{eqnarray}
		\label{Z}
		\mathcal{C}_{m}
		\coloneqq
		\frac{\mathcal{W}_{m}}{2c_{m}^2},
		\quad
		\mathcal{Z}_{m}
		\coloneqq
		A^2 \mathcal{C}_{m} ,
	\end{eqnarray}
	which satisfy $B+\mathcal{Z}_{m}/\mathcal{G}_{T}=3+A(\Sigma+\mathcal{C}_{m})/\Theta$. Substituting Eqs. (\ref{alpha with matter}) and (\ref{beta with matter}) into the action (\ref{action expand with matter}) to eliminate $\alpha$ and $\beta$, we obtain the action in the form
	\begin{eqnarray}
		\label{action expand with matter new}
		S_{\rm pert} 
		=
		S_{S,\mathrm{red}}^{(2)}
		+S_{M}^{(0)}
		+S^{(S)}_{\mathrm{int}}
		+S^{(M)}_{\mathrm{self}}.
	\end{eqnarray}
	Here, 
	\begin{align}
		\label{S2S with matter new}
		\begin{split}
			S_{S,\mathrm{red}}^{(2)}
			&=
			\int \D t \D^3x a^3
			\bigg\{
			\mathcal{G}_{S}\dot{\zeta}^2
			-\frac{\mathcal{F}_{S}}{a^2}(\partial_{i}\zeta)^2
			+\mathcal{W}_{m} 
			\bigg[
			\frac{(D_{t}u_{\sigma}-A\dot{\zeta})^2}{2c_{m}^2}
			-\frac{(\partial_{i}u_{\sigma})^2 }{2a^2}
			+\frac{A}{a^2}\delta^{ij}\partial_{i}\zeta\partial_{j}u_{\sigma}
			\bigg]
			\\
			&+\mathcal{W}_{m} 
			\bigg[
			\frac{(\mathcal{G}_{S}+\mathcal{Z}_{m})}{\mathcal{G}_{T}}u_{\sigma}\dot{\zeta}
			+3\zeta D_{t}u_{\sigma}
			-\frac{\mathcal{C}_{m}}{\Theta}u_{\sigma}D_{t}u_{\sigma}
			+\mathcal{W}_{m}\frac{(\Sigma+\mathcal{C}_{m})}{4\Theta^2}u_{\sigma}^2 \bigg]
			\bigg\},
		\end{split}
		\\
		\label{S int with matter new}
		\begin{split}
			S^{(S)}_{\mathrm{int}}
			&=
			\int {\D}t {\D}^3x~a^3
			\Big\{
			-A\rho\dot{\zeta}
			+A\zeta\partial_{i}j^{i}
			+\tau\zeta
			-\frac{\mathcal{W}_{m}}{2\Theta}\rho u_{\sigma}
			\\
			&-
			a^2\Delta^{-1}\partial_{i}j^{i}
			\big[
			\left(B+\frac{\mathcal{Z}_{m}}{\mathcal{G}_{T}}\right)\dot{\zeta}
			-\frac{\mathcal{C}_{m}}{\Theta}D_{t}u_{\sigma}
			+\frac{(\Sigma+\mathcal{C}_{m})\mathcal{W}_{m}}{2\Theta^2}u_{\sigma}
			\big]
			\Big\},
		\end{split}
		\\
		\label{S self with matter new}
		S^{(M)}_{\mathrm{self}}
		&=
		\int {\D}t {\D}^3x~a^3
		\Big[
		\frac{\rho}{2\Theta}a^2\Delta^{-1}\partial_{i}j^{i}
		+\frac{(\Sigma+\mathcal{C}_{m})}{4\Theta^2}\left(a^2\Delta^{-1}\partial_{i}j^{i}\right)^2
		\Big].
	\end{align}
	For the study of gravitational Cherenkov radiation, $S_{M}^{(0)}$ and $S^{(M)}_{\mathrm{self}}$ are irrelevant, and we need only consider the contributions from $S_{S,{\rm red}}^{(2)}$ and $S^{(S)}_{\mathrm{int}}$. Integrating by parts, we can rewrite $S^{(S)}_{\mathrm{int}}$ in a more useful form
	\begin{eqnarray}
		\label{S int with matter new rewrite}
		S^{(S)}_{\mathrm{int}}
		=
		\int {\D}t {\D}^3x~a^3 
		\left(
		f_{\zeta}\zeta
		+f_{u}u_{\sigma}
		\right),
	\end{eqnarray}
	where
	\begin{align}
		\label{f zeta}
		f_{\zeta}
		&\coloneqq
		\tau
		+A\partial_{i}j^{i}
		+\frac{1}{a^3}\frac{\D}{{\D}t}
		\big[
		a^3A\rho
		+a^5\left(B+\frac{\mathcal{Z}_{m}}{\mathcal{G}_{T}}\right)\Delta^{-1}\partial_{i}j^{i}
		\big],
		\\
		\label{f u}
		f_{u}
		&\coloneqq
		-\frac{\mathcal{W}_{m}}{2\Theta}\rho
		-\frac{a^2\mathcal{W}_{m}}{2\Theta}
		\left(
		\frac{\Sigma+\mathcal{C}_{m}}{\Theta}
		+3H
		\right)
		\Delta^{-1}\partial_{i}j^{i}
		-\frac{1}{a^3}\frac{\D}{{\D}t}
		\left(
		a^5\frac{\mathcal{C}_{m}}{\Theta}\Delta^{-1}\partial_{i}j^{i}
		\right).
	\end{align}
	
	In the high-frequency limit, the terms in the second line of the action (\ref{S2S with matter new}) can be neglected. The scalar modes can then be decoupled by a suitable linear redefinition of the two scalar perturbations. To this end, we define
	\begin{eqnarray}
		\label{xi}
		\xi
		\coloneqq
		\frac{u_{\sigma}}{A}-\zeta,
	\end{eqnarray}	
	so that, in the high-frequency approximation, $S_{S,{\rm red}}^{(2)}$ takes the form
	\begin{eqnarray}
		\label{S2S with matter new decoupled}
		S_{S,\mathrm{red}}^{(2)}
		=
		\int {\D}t {\D}^3x~a^3
		\Big[
		\mathcal{G}_{S}\dot{\zeta}^2
		-\frac{\tilde{\mathcal{F}}_{S}}{a^2}(\partial_{i}\zeta)^2
		+\mathcal{Z}_{m}\dot{\xi}^2
		-\frac{c_{m}^2\mathcal{Z}_{m}}{a^2}(\partial_{i}\xi)^2
		\Big].
	\end{eqnarray}
	Here, $\tilde{\mathcal{F}}_{S}\coloneqq \mathcal{F}_{S}-\frac{1}{2}A^2\mathcal{W}_{m}=\mathcal{F}_{S}-\frac{1}{2}A^2(\rho_{m}+p_{m})$. The linear stability condition then becomes $\mathcal{G}_{S}>0, \tilde{\mathcal{F}}_{S}>0, \mathcal{Z}_{m}>0$, and $c_{m}^2>0$. Thus, in the presence of a perfect fluid, the scalar sector contains two propagating degrees of freedom. One has sound speed $c_m$, while the sound speed of the other is modified from \eqref{cS,stable} to $\tilde{c}_{S}^2\coloneqq \tilde{\mathcal{F}}_{S}/\mathcal{G}_{S}$. Furthermore, the coupling of $\zeta$ and $\xi$ to the particle is given by
	\begin{eqnarray}
		\label{S int with matter new rewrite zeta and xi}
		S^{(S)}_{\mathrm{int}}
		=
		\int {\D}t {\D}^3x~a^3 
		\left(
		\tilde{f}_{\zeta}\zeta
		+f_{\xi}\xi
		\right),
	\end{eqnarray}
	where $\tilde{f}_{\zeta}\coloneqq f_{\zeta}+Af_{u}$ and $f_{\xi} \coloneqq Af_{u}$. In this case, the energy-loss rate due to scalar Cherenkov radiation can be calculated separately for each scalar mode, with the total rate given by the sum of the two contributions.
	
	Varying the action with respect to $\zeta$ and $\xi$ in the high-frequency limit, and adopting a time normalization such that $a\approx1$, we obtain the equations
	\begin{eqnarray}
		\label{Scalar perturbation equation with matter mode 1}
		2(\mathcal{G}_{S}\ddot{\zeta}
		-\tilde{\mathcal{F}}_{S}\Delta\zeta)
		=
		\tilde{f}_{\zeta},
		\\
		\label{Scalar perturbation equation with matter mode 2}
		2\mathcal{Z}_{m} (\ddot{\xi}
		-c_{m}^{2}\Delta\xi)
		=
		f_{\xi}.
	\end{eqnarray}
	Using the conservation equation (\ref{conservation equation of matter}) for the particle, the source terms can be approximated in the high-frequency limit as
	\begin{eqnarray}
		\label{f zeta and f xi in high high-frequency limit}
		\tilde{f}_{\zeta}
		=
		\left(\dot{A}-\frac{c_{m}^{2}\mathcal{Z}_{m}}{\mathcal{G}_{T}}\right)\rho
		+(1-HA)\tau
		-a^{2}B\Delta^{-1}\ddot{\rho},
		\quad
		f_{\xi}
		=
		\frac{\mathcal{Z}_{m}}{\mathcal{G}_{T}}
		\left(
		a^2\Delta^{-1}\ddot{\rho}
		-c_{m}^2\rho
		\right).
	\end{eqnarray}
	Making a change of variables analogous to that in Eq. (\ref{zeta bar}),
	\begin{eqnarray}
		\label{zeta bar and xi bar}
		\bar{\zeta}
		\coloneqq
		\zeta
		+\frac{1}{2\mathcal{G}_{T}}\Delta^{-1}\rho,	
		\quad
		\bar{\xi}
		\coloneqq
		\xi
		-\frac{1}{2\mathcal{G}_{T}}\Delta^{-1}\rho,
	\end{eqnarray}
	we can rewrite Eq. (\ref{Scalar perturbation equation with matter mode 1}) as
	\begin{align}
		\label{Scalar perturbation equation with matter mode 1 zeta bar}
		\begin{split}
			2(\mathcal{G}_{S}\ddot{\bar{\zeta}}
			-\tilde{\mathcal{F}}_{S}\Delta\bar{\zeta})
			&=
			\left(\dot{A}-\frac{\tilde{\mathcal{F}}_{S}}{\mathcal{G}_{T}}-\frac{c_{m}^{2}\mathcal{Z}_{m}}{\mathcal{G}_{T}}\right)\rho +(1-HA)\tau
			\\
			&=
			\left(\dot{A}-\frac{\mathcal{F}_{S}}{\mathcal{G}_{T}}\right)\rho
			+(1-HA)\tau.
		\end{split}
	\end{align}
	Dividing both sides of the above equation by $2\mathcal{G}_{S}$, we see that it takes exactly the same form as Eq. (\ref{Scalar perturbation equation in scalar case simpilfy 3}), with $c_S^2$ replaced by $\tilde{c}_{S}^2$. Similarly, the energy flux for this mode is obtained simply by replacing $\mathcal{F}_{S}$ with $\tilde{\mathcal{F}}_{S}$ in Eq. (\ref{tSi0}). Thus, in the presence of a perfect fluid, the particle’s energy-loss rate due to the scalar mode propagating at speed $\tilde{c}_{S}$ retains the form of Eq. (\ref{dE/dt Horndeski scalar}), with $c_{S}$ replaced by $\tilde{c}_{S}$:
	\begin{eqnarray}
		\label{dE/dt Horndeski scalar with matter mode 1}
		\frac{{\D}E}{{\D}t}
		=
		-\frac{\theta(v-\tilde{c}_{S}) m^2}{64\pi  \tilde{c}_{S}^2 v \gamma^2 \mathcal{G}_{S}}
		\left[
		Q_{T}
		+\left(2\gamma^2-1\right)Q_{B}
		\right]^2
		\left(
		\Lambda_{\mathrm{UV,S}}^2
		-\Lambda_{\mathrm{IR,S}}^2
		\right).
	\end{eqnarray}
	For the mode propagating at speed $c_m$, the change of variables (\ref{zeta bar and xi bar}) transforms Eq. (\ref{Scalar perturbation equation with matter mode 2}) into
	\begin{eqnarray}
		\label{Scalar perturbation equation with matter mode 2 xi bar}
		2\mathcal{Z}_{m} (\ddot{\bar{\xi}}
		-c_{m}^{2}\Delta\bar{\xi})
		\approx
		0.
	\end{eqnarray}
	Thus, at leading order in the high-frequency limit, the energy-loss rate due to Cherenkov radiation from the scalar mode propagating at speed $c_m$ is negligible. Its contribution requires a next-to-leading-order calculation.
	
	\section{Summary and conclusions}
	\label{sec: summary}
	
	In this paper, we have developed a systematic framework for calculating scalar and tensor gravitational Cherenkov radiation in full Horndeski theory on FLRW backgrounds, within the high-frequency and adiabatic approximations. Starting from the same perturbative action, we have obtained the particle’s energy-loss rates using both classical and QFT methods. 
	
	We first present our calculations for a cosmological background driven solely by the Horndeski scalar field $\phi$. In the classical calculation, we have identified the retarded radiative solutions for tensor and scalar gravitational waves, and derived the energy fluxes of the corresponding modes via Noether’s theorem. We have thus obtained the scalar and tensor Cherenkov radiation rates of a matter particle given by Eqs. \eqref{dE/dt Horndeski scalar} and \eqref{dE/dt=int over t tensor}. In the QFT calculation, in turn, we have computed the scalar and tensor Cherenkov radiation rates of a matter particle at tree level in the interaction picture using the Schwinger-Keldysh formalism. By taking the WKB limit $\hbar\to0$ and adopting a wave-packet description of the matter source, we have further examined the point-particle limit of the QFT results and found agreement with the classical calculation.
	
	We have also extended the calculation to include a perfect fluid in the cosmological background. At leading order in the high-frequency approximation, the tensor radiation rate remains unchanged, while the scalar radiation rate retains its form by replacing $c_S$ with $\tilde{c}_{S}$ in Eq. (\ref{dE/dt Horndeski scalar}). The additional scalar mode associated with the fluid gives a negligible contribution to radiation at this order.
	
	Notably, derivative interactions involving $G_3$ can enable scalar Cherenkov radiation even when $G_4$ is constant, $G_5=0$, and tensor modes propagate at the speed of light. The scalar mode can couple to matter not only through the trace of its energy-momentum tensor but also through an additional combination of its components. This allows even particles with a traceless energy-momentum tensor, such as photons, to emit scalar gravitational Cherenkov radiation under suitable conditions.
	In Appendix~\ref{app:photon-source}, we extend the same QFT-style calculations to the case of a minimally coupled photon source. Provided that these theories remain valid up to sufficiently high energies, photons could lose energy through gravitational Cherenkov
	radiation during propagation, in addition to that caused by cosmic expansion. Such an effect could produce observable astrophysical and cosmological signatures and warrants further investigation. 
	For example, this phenomenon should enable us to put constraints on the $G_3$ interaction from observations of gamma-ray bursts. 
	
	Finally, we note that, from an EFT perspective, a particle's gravitational Cherenkov energy-loss rate also depends on the theory's cutoff scale. For the leading classical rates, the magnitude of the energy loss scales as $\Lambda_{\mathrm{UV}}^2$ when the UV cutoff sets the upper integration
	limit and the IR cutoff is negligible. Ref.~\cite{Kimura:2011qn} treats Horndeski theory as fundamental and investigates tensor gravitational Cherenkov radiation, obtaining a bound that requires the tensor-mode propagation speed to satisfy $c_T\gtrsim1$. Together with the constraints from GW170817, this bound severely restricts the parameter space of Horndeski theory. However, if Horndeski theory is treated as a low-energy EFT with a cutoff at the dark-energy scale, gravitational Cherenkov radiation may be unable to place useful bounds on $c_T$. Moreover, for some Horndeski models of dark energy, the EFT cutoff may lie close to or below the frequency band probed by GW170817 \cite{deRham:2018red}. In such cases, the tensor propagation speed measured in that band need not coincide with the low-frequency value predicted by the EFT. Depending on the theory's behavior near and above the cutoff, parameter regions with a low-frequency tensor speed $c_T<1$ may therefore remain compatible with GW170817. These regions could be tested through lower-frequency gravitational-wave observations with future space-based detectors or pulsar timing arrays.

	The interplay between the cutoff scale and the propagation speed suggests at least two complementary directions for future research. One is to investigate theories with sufficiently high cutoff scales, including ghost-condensate models underlying ghost inflation, although their dispersion relations require separate consideration. The implications of gravitational Cherenkov radiation
	for candidate ultraviolet-complete frameworks, such as Ho\v{r}ava-Lifshitz gravity, also warrant further investigation. A second direction is to investigate low-energy effective models with propagation speeds close to zero, for which
	enhanced gravitational Cherenkov losses may yield useful constraints even when the cutoff scale is low. Building on the systematic approach presented in this paper, we will investigate the phenomenology of these models in future work.
	
	\vspace{0.7cm}
	
	{\bf Acknowledgments:} YD thanks Professor Yu-Xiao Liu for helpful discussions. YD is supported in part by the National Natural Science Foundation of China (Grants No. 123B2074 and 12247101). The work of MAG, PP, and GT was supported by IBS under the project code, IBS-R018-D3. The work of SM was supported in part by JSPS (Japan Society for the Promotion of Science) KAKENHI Grant No.\ JP24K07017 and No.\ JP26K25627, and World Premier International Research Center Initiative (WPI), MEXT, Japan. 
	
	\vspace{0.7cm}

	\vspace{0.0cm}
	\appendix
	
	\section{Horndeski background coefficients}
	\label{app:horndeski-coefficients}
	The background coefficients $\Sigma$ and $\Theta$
	appearing in the quadratic scalar action are given by
	\begin{eqnarray}
		\label{Sigma}
		\Sigma
		\!&\coloneqq&\!
		\frac{\Mpl^2}{2}
		\Big\{
		X G_{2,X}
		+2X^2 G_{2,XX}
		+12H \dot{\bar{\phi}}X G_{3,X}
		\nonumber \\
		\!&+&\!
		6H\dot{\bar{\phi}}X^2G_{3,XX}
		-2XG_{3,\phi}
		-2X^2G_{3,\phi X}
		-6H^2G_{4}
		\nonumber \\
		\!&+&\!
		6\big[
		H^2\left(
		7XG_{4,X}
		+16X^{2}G_{4,XX}
		+4X^3G_{4,XXX}
		\right)
		\nonumber \\
		\!&-&\!
		H\dot{\bar{\phi}}
		\left(
		G_{4,\phi}
		+5XG_{4,\phi X}
		+2X^2G_{4,\phi XX}
		\right)
		\big]
		\nonumber \\
		\!&+&\!
		30H^3\dot{\bar{\phi}}XG_{5,X}
		+26H^{3}\dot{\bar{\phi}}X^2G_{5,XX}
		\nonumber\\
		\!&+&\!
		4H^3\dot{\bar{\phi}}X^3G_{5,XXX}
		-6H^2X
		\left(
		6G_{5,\phi}
		+9XG_{5,\phi X}
		+2X^2G_{5,\phi XX}
		\right)
		\Big\},
		\\
		\label{Theta}
		\Theta
		\!&\coloneqq&\!
		\frac{\Mpl^2}{2}
		\Big\{
		-\dot{\bar{\phi}}XG_{3,X}
		+2HG_{4}
		-8HXG_{4,X}
		-8HX^2G_{4,XX}
		+\dot{\bar{\phi}}G_{4,\phi}
		+2X\dot{\bar{\phi}}G_{4,\phi X}
		\nonumber \\
		\!&-&\!
		H^2\dot{\bar{\phi}}
		\left(
		5XG_{5,X}
		+2X^2G_{5,XX}
		\right)
		+2HX
		\left(
		3G_{5,\phi}
		+2XG_{5,\phi X}
		\right)
		\Big\}. \label{def-Theta}
	\end{eqnarray}
	
	\section{Classical calculation of ${\D}E/{\D}t$}
	\label{app:Classical Calculation of dE/dt}
	
	To proceed with the calculation, we need to consider different cases depending on the value of $s^2$. For $v<c_{S}$, namely $s^2<0$, a further integration of Eq. (\ref{partial 0 barzeta 3}) gives
	\begin{eqnarray}
		\label{partial 0 barzeta 4 v<cs}
		\widetilde{\partial_{0}\bar{\zeta}}\left(\omega,\overrightarrow{x_{0}}\right)
		=
		\frac{i \omega q_{s}\gamma m \left(v^2+n_{s}\right) }{2\pi v c_{S}^{2}}
		K_{0}\left(R\abs{s\omega}\right),
	\end{eqnarray}
	where, $K_{0}$ denotes the modified Bessel function of the second kind. Since the calculation is independent of the choice of $R$ within the adiabatic approximation, we take the limit $R\rightarrow\infty$. In this limit, $K_0$ satisfies the asymptotic relation:
	\begin{eqnarray}
		\label{K_0 asymptotic relation}
		K_{0}\left(z\right)
		\sim
		\sqrt{\frac{\pi}{2z}}e^{-z},
		\quad
		\abs{z}\rightarrow\infty \land
		\abs{\arg{z}}<\frac{3\pi}{2}.
	\end{eqnarray}
	Therefore, by using the above asymptotic expression, we find that Eq. (\ref{partial 0 barzeta 4 v<cs}) contains an exponentially decaying factor, which vanishes rapidly in the limit $R \rightarrow \infty$. Consequently, we obtain
	\begin{eqnarray}
		\label{partial 0 barzeta 4 v<cs 2}
		\widetilde{\partial_{0}\bar{\zeta}}\left(\omega,\overrightarrow{x_{0}}\right)
		=
		\frac{i \omega q_{s}\gamma m \left(v^2+n_{s}\right) }{2\pi v c_{S}^{2}}
		\sqrt{\frac{\pi}{2R\abs{s\omega}}}e^{-R\abs{p\omega}}
		=
		0.
	\end{eqnarray}
	
	For $\widetilde{\partial_{i}\bar{\zeta}}\left(\omega,\overrightarrow{x_{0}}\right)$, Eq. (\ref{barzeta in Horndeski Fourier space}) allows us to express it in terms of $\widetilde{\partial_{0}\bar{\zeta}}\left(\omega,\overrightarrow{x_{0}}\right)$, such that
	\begin{eqnarray}
		\label{partial x y z barzeta}
		\widetilde{\partial_{x}\bar{\zeta}}\left(\omega,\overrightarrow{x_{0}}\right)
		=
		-\frac{1}{v}\widetilde{\partial_{0}\bar{\zeta}}\left(\omega,\overrightarrow{x_{0}}\right),
		\quad
		\widetilde{\partial_{y}\bar{\zeta}}\left(\omega,\overrightarrow{x_{0}}\right)
		=
		-\frac{1}{i\omega}\frac{\D}{{\D}R}\widetilde{\partial_{0}\bar{\zeta}}\left(\omega,\overrightarrow{x_{0}}\right),
		\quad
		\widetilde{\partial_{z}\bar{\zeta}}\left(\omega,\overrightarrow{x_{0}}\right)
		=0.
	\end{eqnarray}
	Therefore, $\widetilde{\partial_{a}\bar{\zeta}}\left(\omega,\overrightarrow{x_{0}}\right)=0$. According to Eq. (\ref{dE/dt=int over omega}), this implies that no Cherenkov radiation occurs when the particle speed $v$ is lower than the propagation speed of scalar gravitational waves $c_{S}$.
	
	We now turn to the case $v>c_{S}$, namely $s^{2}>0$. In this regime, the particle speed $v$ exceeds the propagation speed of scalar gravitational waves $c_{S}$, allowing for the possibility of Cherenkov radiation. In this case, a further integration of Eq. (\ref{partial 0 barzeta 3}) yields
	\begin{eqnarray}
		\label{partial 0 barzeta 4 v>cs}
		\widetilde{\partial_{0}\bar{\zeta}}\left(\omega,\overrightarrow{x_{0}}\right)
		=
		\frac{i \omega q_{s}\gamma m \left(v^2+n_{s}\right) }{2\pi v c_{S}^{2}}
		K_{0}\left(-iRs\omega\right).
	\end{eqnarray}
	It should be noted that the argument of $K_{0}$ here is different from that in Eq. (\ref{partial 0 barzeta 4 v<cs}). This is because, after introducing the $i \epsilon$ prescription, the analytic continuation requires a specific choice of branch for the square root, leading to different arguments of $K_{0}$. By using the asymptotic expression (\ref{K_0 asymptotic relation}), Eq. (\ref{partial 0 barzeta 4 v>cs}) reduces in the limit $R\rightarrow\infty$ to \footnote{Alternatively, by replacing $J_0(Rk_{r})$ in Eq. (\ref{partial 0 barzeta 3}) with its asymptotic expression $\sqrt{\frac{2}{\pi R k_{r}}} \cos(Rk_{r}-\pi/4)$ in the limit $Rk_{r}\rightarrow\infty$, and then choosing an appropriate contour in the complex plane to evaluate the integral using the residue theorem, we obtain the same result as Eq. (\ref{partial 0 barzeta 4 v>cs}). Although the asymptotic expression of $J_0(Rk_{r})$ is not valid in the vicinity of $k_{r}=0$, the contribution from this region to the integral in Eq. (\ref{partial 0 barzeta 3}) is subleading in the limit $R\rightarrow\infty$ and can therefore be neglected compared with the leading contribution from the poles of the integrand.}
	\begin{eqnarray}
		\label{partial 0 barzeta 4 v>cs 2}
		\widetilde{\partial_{0}\bar{\zeta}}\left(\omega,\overrightarrow{x_{0}}\right)
		=
		-\frac{ \omega q_{s}\gamma m \left(v^2+n_{s}\right) }{4 v c_{S}^{2}}
		\sqrt{\frac{2}{\pi R s \abs{\omega}}}
		e^{i\left(Rs\omega-\frac{\pi}{4}\right)},\quad (\omega>0),
	\end{eqnarray}
	and the result for $\omega<0$ follows from the reality condition $\widetilde{\partial_0\bar\zeta}(\omega)=\widetilde{\partial_0\bar\zeta}(-\omega)^*$. The expression for $\widetilde{\partial_{i}\bar{\zeta}}\left(\omega,\overrightarrow{x_{0}}\right)$ can be similarly derived from Eq. (\ref{partial x y z barzeta}).
	Substituting the above asymptotic solutions into Eq. (\ref{dE/dt=int over omega}), we retain only the leading contribution in the far-zone limit $R\rightarrow\infty$. Terms suppressed by additional powers of $1/R$ vanish in this limit and are therefore neglected. The particle’s energy-loss rate is then given by
	\begin{align}
		\label{dE/dt Horndeski scalar-app}
		\begin{split}
			\frac{{\D}E}{{\D}t}
			&=
			-2\theta(v-c_{S})\mathcal{F}_{S}
			\frac{q_{s}^{2}\gamma^{2}m^{2}\left(v^{2}+n_{s}\right)^{2}}{4\pi v c_{S}^{4}}
			\int^{\Lambda_{\mathrm{UV,S}}}_{\Lambda_{\mathrm{IR,S}}} \D \omega\, \omega
			\\
			&=
			-\theta(v-c_{S})\frac{m^2}{64\pi  c_{S}^2 v \gamma^2 \mathcal{G}_{S}}
			\left[
			Q_{T}
			+\left(2\gamma^2-1\right)Q_{B}
			\right]^2
			\left(
			\Lambda_{\mathrm{UV,S}}^2
			-\Lambda_{\mathrm{IR,S}}^2
			\right).
		\end{split}
	\end{align}

	\section{Photon source}
	\label{app:photon-source}
	
	\subsection{Scalar Cherenkov radiation from a photon}
	
	We describe the photon by a minimally coupled Maxwell field. For the free
	photon modes, we use the gauge conditions shown below:
	\begin{equation}
		S_A=-\frac14\int {\D}^4x\sqrt{-g}\,F_{\mu\nu}F^{\mu\nu},
		\qquad A_0=0,\qquad \partial_iA_i=0.
		\label{eq:photon-action}
	\end{equation}
	With $\bm{\mathcal E}=-\bm A'$, $\bm{\mathcal B}=\bm\nabla\times\bm A$,
	and $\mathscr U_A=\bm{\mathcal E}^{\,2}+\bm{\mathcal B}^{\,2}$,
	\begin{equation}
		\delta T=0,
		\quad 
		\delta\mathcal B=\frac{\mathscr U_A}{a^4},
		\quad
		H_I=\frac{g_B}{a}\int {\D}^3x\,\hat v:\!\hat{\mathscr U}_A\!:,
		\quad 
		g_B=\frac{Q_B}{2\sqrt{2\GS}}.
		\label{eq:photon-scalar-Hamiltonian}
	\end{equation}
	At first order in the interaction, $H_I=-L_I$ when expressed in terms of
	the free canonical momenta.
	
	Here $v$ is the canonically normalized scalar field,
	\[
	v \equiv \zeta_c
	= a\sqrt{2\mathcal{G}_S}\,\bar{\zeta}.
	\]
	The coefficient of the leading nonlocal interaction is
	\[
	g_{\rm nl}
	\equiv \frac{\sqrt{\mathcal{G}_S/2}}{\mathcal{G}_T}.
	\]
	We write $c_s=c_S$ for the scalar propagation speed. We keep only the
	local interaction, assuming the scalar WKB approximation in
	Eq.~\eqref{fk up}. For $g_B\neq0$, we also require
	\begin{equation}
		\frac{|g_{\rm nl}|c_s}{2|g_B|K_{\rm IR}^{(S)}}
		\left|2H+
		\frac{\dot{\mathcal{G}}_T}{\mathcal{G}_T}\right|\ll1
		\label{eq:photon-scalar-local-dominance}
	\end{equation}
	throughout the time interval considered.
	
	If $g_B=0$, the local interaction gives no scalar emission.
	However, the condition above cannot be used because it divides
	by $|g_B|$. The nonlocal interaction must then be checked
	separately.

	The free photon modes and the initial state of an unpolarized photon are
	\begin{align}
		\hat A_i&=\frac1{\sqrt{V_c}}\sum_{\bm q,s}
		\left[\epsilon_i^{(s)}(\bm q)\hat d_{\bm q,s}
		\frac{e^{-iq\eta+i\bm q\cdot\bm x}}{\sqrt{2q}}
		+\mathrm{h.c.}\right],
		\qquad [\hat d_{\bm q,s},\hat d_{\bm r,t}^{\dagger}]
		=\delta_{\bm q\bm r}\delta_{st},
		\label{eq:photon-mode-expansion}\\
		\rho_{\rm in}&=\rho_\gamma\otimes|0\rangle_v{}_v\!\langle0|,
		\qquad \rho_\gamma=\frac12\sum_s|\bm p,s\rangle_\gamma
		{}_\gamma\!\langle\bm p,s|,
		\qquad |\bm p,s\rangle_\gamma=\hat d_{\bm p,s}^{\dagger}|0\rangle_\gamma.
		\label{eq:photon-initial-state}
	\end{align}
	Here $V_c$ is the comoving volume used to normalize the modes.
	The polarization vectors satisfy $\bm q\cdot\bm\epsilon^{(s)}=0$ and
	$\bm\epsilon^{(s)*}\cdot\bm\epsilon^{(t)}=\delta_{st}$.
	Using the scalar expansion \eqref{evolve zetac}, the
	part of the interaction that leaves the photon number unchanged is
	\begin{align}
		H_{I,{\rm Ch}}&=\sum_{\bm k}
		\left(\hat a_{\bm k}^{\dagger}\hat J_{\bm k}
		+\hat a_{\bm k}\hat J_{\bm k}^{\dagger}\right),
		\label{eq:photon-HI-J}\\
		\hat J_{\bm k}&=\frac{g_B f_k^*}{a\sqrt{V_c}}
		\sum_{\bm q,s,t}\sqrt{qr}\,\mathscr P_{ts}(\bm r,\bm q)
		e^{i(r-q)\eta}\hat d_{\bm r,t}^{\dagger}\hat d_{\bm q,s},
		\qquad \bm r=\bm q-\bm k,\quad r=|\bm r|,
		\label{eq:photon-inin-mode-kernel}\\
		\mathscr P_{ts}(\bm r,\bm q)&=
		\bm\epsilon^{(t)*}(\bm r)\cdot\bm\epsilon^{(s)}(\bm q)
		+\bm b^{(t)*}(\bm r)\cdot\bm b^{(s)}(\bm q),
		\qquad \bm b^{(s)}(\bm q)=\hat{\bm q}\times\bm\epsilon^{(s)}(\bm q).
		\label{eq:photon-polarization-contraction}
	\end{align}
	Normal ordering is defined with respect to the free photon vacuum.
	Terms that create or annihilate photon pairs do not contribute to the
	Cherenkov process considered here.
	
	For $N_{\bm k}=\hat a_{\bm k}^{\dagger}\hat a_{\bm k}$, the in--in
	expansion and scalar-vacuum contraction give
	\begin{align}
		\begin{split}
			\langle N_{\bm k}(\eta)\rangle_{\rm Ch}^{(2)}
			&=-\int_{\eta_i}^{\eta}{\D}\eta_2\int_{\eta_i}^{\eta_2}{\D}\eta_1\,
			\big\langle[H_{I,{\rm Ch}}(\eta_1),
			[H_{I,{\rm Ch}}(\eta_2),N_{\bm k}]]\big\rangle_0
			\\
			&=\int_{\eta_i}^{\eta}{\D}\eta_2\int_{\eta_i}^{\eta_2}{\D}\eta_1\,
			\big\langle J_{\bm k}^{\dagger}(\eta_1)J_{\bm k}(\eta_2)
			+J_{\bm k}^{\dagger}(\eta_2)J_{\bm k}(\eta_1)\big\rangle_\gamma
			\\
			&=\int_{\eta_i}^{\eta}{\D}\eta_1\int_{\eta_i}^{\eta}{\D}\eta_2\,
			\big\langle J_{\bm k}^{\dagger}(\eta_1)J_{\bm k}(\eta_2)\big\rangle_\gamma.
		\end{split}
		\label{eq:photon-inin-nested}
	\end{align}
	Here $\langle\cdots\rangle_0=\operatorname{Tr}(\rho_{\rm in}\cdots)$
	and $\langle\cdots\rangle_\gamma=\operatorname{Tr}_\gamma(\rho_\gamma\cdots)$.
	Using indices that specify both momentum and polarization, we obtain
	\begin{equation}
		\langle d_\alpha^\dagger d_\beta\rangle_\gamma
		=\frac12\delta_{\alpha\beta}\delta_{\bm q_\alpha,\bm p},
		\qquad
		\langle d_\alpha^\dagger d_\beta d_\gamma^\dagger d_\delta\rangle_\gamma
		=\delta_{\beta\gamma}\langle d_\alpha^\dagger d_\delta\rangle_\gamma.
		\label{eq:photon-four-operator-contraction}
	\end{equation}
	The normally ordered four-operator term vanishes in a one-photon state.
	With $\bm p_f=\bm p-\bm k$, $p_f=|\bm p_f|$, and
	$\nu=\hat{\bm p}\cdot\hat{\bm p}_f$, the polarization sum is
	$\frac12\sum_{s,t}|\mathscr P_{ts}(\bm p_f,\bm p)|^2=(1+\nu)^2$.
	Consequently,
	\begin{equation}
		\langle N_{\bm k}(\eta)\rangle_{\rm Ch}^{(2)}
		=\frac{pp_f(1+\nu)^2}{V_c}
		\int_{\eta_i}^{\eta}{\D}\eta_1\int_{\eta_i}^{\eta}{\D}\eta_2\,
		\frac{g_B(\eta_1)g_B(\eta_2)}{a(\eta_1)a(\eta_2)}
		f_k(\eta_1)f_k^*(\eta_2)e^{i(p_f-p)(\eta_2-\eta_1)}.
		\label{eq:photon-inin-finite-time}
	\end{equation}
	
	Over a conformal-time interval $L=\eta-\eta_i$ in which the background
	changes negligibly, the physical duration is $T=a_*L$.
	A subscript $*$ on a background quantity denotes its value at a reference
	time in this interval.
	Using the WKB modes, the time integral becomes
	\begin{equation}
		\int_0^L\D\eta_1\int_0^L\D\eta_2\,
		e^{i\Delta_k(\eta_2-\eta_1)}
		=\frac{4\sin^2(\Delta_kL/2)}{\Delta_k^2}
		\longrightarrow 2\pi L\,\delta(\Delta_k),
		\qquad \Delta_k=p_f+c_sk-p.
		\label{eq:photon-inin-time-kernel}
	\end{equation}
	When the conditions stated below hold, this gives the production rate
	per unit physical time:
	\begin{equation}
		\left.\dot N_{\bm k}\right|_{\rm Ch}
		=\frac{\pi g_B^2pp_f(1+\nu)^2}{a_*^3V_c c_sk}
		\delta(p-p_f-c_sk).
		\label{eq:photon-inin-mode-rate}
	\end{equation}
	We define the physical momenta $P=p/a_*$, $P_f=p_f/a_*$, $K=k/a_*$ and
	$\mu=\hat{\bm P}\cdot\hat{\bm K}$.  For $0<c_s<1$,
	\begin{gather}
		P_f=P-c_sK,\qquad
		\mu_*^{(S)}(K)=c_s+\frac{1-c_s^2}{2P}K,
		\qquad
		\delta(P-P_f-c_sK)=\frac{P_f}{PK}\delta(\mu-\mu_*^{(S)}),
		\label{eq:photon-scalar-kinematics}\\
		K_{\max}^{(S)}=\min\!\left\{\frac{2P}{1+c_s},K_{\rm UV}^{(S)}\right\},
		\qquad
		F_S(K)\equiv PP_f(1+\nu),
		\nonumber\\
		F_S(K)=2P(P-c_sK)-\frac{1-c_s^2}{2}K^2.
		\label{eq:photon-scalar-FS}
	\end{gather}
	
	The momenta included in the calculation must lie within the range where
	the effective theory applies. The effects of preparing the initial state
	must also be small, or separated from the radiation, as discussed after
	Eq.~\eqref{eq:phT-rate-window}. The time interval must be long enough to
	use the delta function, but short enough that background evolution changes
	the phase and coefficients negligibly. For $d_-(K)>0$, we require
	
	$$
	T^{-1}\ll \min\{c_sK,d_-(K)\},\qquad
	|K\dot c_s|T^2\ll1,\qquad
	T\ll t_{\rm var},\Gamma^{-1},
	$$
	
	where
	
	$$
	d_-(K)=P-c_sK-|P-K|.
	$$
	
	Here $t_{\rm var}$ is the shortest time over which the background
	coefficients change appreciably, and $\Gamma$ is the total graviton
	emission rate for the incident photon over the momenta included in the
	calculation. The condition $\Gamma T\ll1$ keeps the emission probability
	small over this interval.
	
	When $d_-(K)$ is close to zero, use the finite-time expression unless the
	contribution from these momenta has been shown to be negligible in the
	calculated rate.
	
	Summing over modes and multiplying by the graviton energy $c_sK$ gives
	\begin{equation}
		\left.\dot E_S\right|_{\rm Ch}
		=\frac{\ThetaH(1-c_s)\ThetaH(K_{\max}^{(S)}-K_{\rm IR}^{(S)})g_B^2}
		{4\pi P^2}
		\int_{K_{\rm IR}^{(S)}}^{K_{\max}^{(S)}}\D K\,K F_S^2(K).
		\label{eq:photon-scalar-energy-rate}
	\end{equation}
	For $K_{\rm IR}^{(S)}<K<K_{\max}^{(S)}$, $\D\dot E_S/\D K=c_sK\,\D\dot N_S/\D K$.
	
	Energy conservation gives $\left.\dot P\right|_{\rm Ch}=-\left.\dot E_S\right|_{\rm Ch}$.
	For $0<K_{\rm IR}^{(S)}<K_{\rm UV}^{(S)}\ll P$,
	\begin{equation}
		\left.\dot E_S\right|_{\rm Ch}
		=\ThetaH(1-c_s)\frac{Q_B^2P^2}{16\pi\GS}
		\left[\left(K_{\rm UV}^{(S)}\right)^2-
		\left(K_{\rm IR}^{(S)}\right)^2\right]
		\left[1+\mathcal O\!\left(\frac{K_{\rm UV}^{(S)}}P\right)\right].
		\label{eq:photon-scalar-soft-power}
	\end{equation}
	Taking $m\to0$ at fixed energy $\mathcal{E}=\gamma m$, so that
	$\gamma\to\infty$, $\beta\to1$, and $\mathcal{E}=P$, Eq.~\eqref{dE/dt scalar QFT point-particle limit} reduces to the negative of the leading term
	in Eq.~\eqref{eq:photon-scalar-soft-power}.
	Here $\beta$ is the massive particle's speed and
	$\gamma=(1-\beta^2)^{-1/2}$.
	
	\subsection{Tensor Cherenkov radiation from a photon}
	\label{subsec:photon-tensor-final}
	
	We consider
	\begin{equation}
		\gamma(\bm p,s)\to\gamma(\bm p_f,t)+w(\bm k,\lambda),
		\qquad \bm p_f=\bm p-\bm k,
	\end{equation}
	over an interval in which the FLRW background changes negligibly.
	The canonically normalized tensor field and its coupling are defined by
	\begin{equation}
		z_\gamma=a\sqrt{\frac{\mathcal{G}_{T}}{2}},
		\qquad
		w_{ij}=z_\gamma\gamma_{ij},
		\qquad
		g_\gamma=\frac1{\sqrt{2\mathcal{G}_{T}}},
		\qquad
		c_T^2=\frac{\mathcal{F}_{T}}{\mathcal{G}_{T}},
		\qquad
		\frac1{2z_\gamma}=\frac{g_\gamma}{a}.
		\label{eq:phT-normalization}
	\end{equation}
	
	Starting from
	\begin{equation}
		S_A=-\frac14\int
		{\D}^4x\sqrt{-g}\,F_{\mu\nu}F^{\mu\nu},
		\qquad
		{\D}s^2=a^2\left[-{\D}\eta^2+(\delta_{ij}+\gamma_{ij}){\D} x^i{\D} x^j\right],
	\end{equation}
	we define
	\begin{equation}
		F_{0i}=A_i'-\partial_iA_0,\qquad
		\mathcal E_i=-A_i',\qquad
		\mathcal B_i=\frac12\epsilon_{ij\ell}F_{j\ell}.
	\end{equation}
	Using $\gamma_{ii}=0$,
	\begin{align}
		S_A
		&=
		S_{A,0}
		+\frac12\int {\D}\eta {\D}^3x\,\gamma_{ij}
		\left[-F_{0i}F_{0j}+F_{i\ell}F_{j\ell}\right]
		+\mathcal O(\gamma^2A^2)
		\nonumber\\
		&=
		S_{A,0}
		-\frac12\int {\D}\eta {\D}^3x\,\gamma_{ij}
		\left(\mathcal E_i\mathcal E_j+\mathcal B_i\mathcal B_j\right)
		+\mathcal O(\gamma^2A^2).
		\label{eq:phT-cubic-action-raw}
	\end{align}
	In Coulomb gauge, $\partial_iA_i=0$, Gauss's law gives
	\begin{equation}
		\nabla^2A_0^{(1)}
		=-\partial_i(\gamma_{ij}A_j'),
		\qquad
		-\int {\D}^4x\,A_i'\partial_iA_0^{(1)}
		=\int {\D}^4x\,A_0^{(1)}\partial_iA_i'=0,
	\end{equation}
	so $A_0^{(1)}$ does not modify the interaction at cubic order. Therefore
	\begin{align}
		S_{\gamma AA}
		&=-\int {\D}\eta {\D}^3x\,\frac{g_\gamma}{a}\,
		w_{ij}(\mathcal E_i\mathcal E_j+\mathcal B_i\mathcal B_j),
		\label{eq:phT-cubic-action}\\
		H_{I,\gamma T}
		&=\frac{g_\gamma}{a}\int {\D}^3x\,\hat w_{ij}
		:\!\left(\hat{\mathcal E}_i\hat{\mathcal E}_j+
		\hat{\mathcal B}_i\hat{\mathcal B}_j\right)\!: .
		\label{eq:phT-HI}
	\end{align}
	
	We expand the fields as
	\begin{align}
		\hat A_i
		&=\frac1{\sqrt{V_c}}\sum_{\bm q,s}
		\left[
		\epsilon_i^{(s)}(\bm q)\hat d_{\bm q,s}
		\frac{e^{-iq\eta+i\bm q\cdot\bm x}}{\sqrt{2q}}
		+{\rm h.c.}\right],\\
		\hat w_{ij}
		&=\frac1{\sqrt{V_c}}\sum_{\bm k,\lambda}
		\left[
		e_{ij}^{(\lambda)}(\bm k)\hat c_{\lambda,\bm k}
		h_k e^{i\bm k\cdot\bm x}+{\rm h.c.}\right],
	\end{align}
	where
	\begin{equation}
		h_k''+\left(c_T^2k^2-\frac{z_\gamma''}{z_\gamma}\right)h_k=0,
		\qquad
		h_kh_k^{*\prime}-h_k^*h_k'=i.
	\end{equation}
	Define
	\begin{equation}
		\bm b^{(s)}(\bm q)=\hat{\bm q}\times\bm\epsilon^{(s)}(\bm q),
	\end{equation}
	and
	\begin{equation}
		\mathscr T_{ts}^{(\lambda)}(\bm r,\bm q;\bm k)
		=
		e_{ij}^{(\lambda)*}(\bm k)
		\left[
		\epsilon_i^{(t)*}(\bm r)\epsilon_j^{(s)}(\bm q)
		+b_i^{(t)*}(\bm r)b_j^{(s)}(\bm q)
		\right].
		\label{eq:phT-Tkernel}
	\end{equation}
	The part of the interaction that emits a tensor graviton and leaves the
	photon number unchanged is
	\begin{equation}
		H_{I,\gamma T}^{(+)}
		=
		\frac{g_\gamma}{a\sqrt{V_c}}
		\sum_{\bm q,\bm k,s,t,\lambda}
		\sqrt{qr}\,
		\mathscr T_{ts}^{(\lambda)}
		h_k^*e^{i(r-q)\eta}
		\hat c_{\lambda,\bm k}^{\dagger}
		\hat d_{\bm r,t}^{\dagger}\hat d_{\bm q,s},
		\qquad
		\bm r=\bm q-\bm k.
		\label{eq:phT-Hplus}
	\end{equation}
	For the one-photon process,
	\begin{equation}
		\mathcal C_{if,\gamma T}^{(\lambda;ts)}
		=g_\gamma pp_f\,\mathscr T_{ts}^{(\lambda)},
		\qquad
		p_f=|\bm p-\bm k|.
		\label{eq:phT-Cif}
	\end{equation}
	
	We choose $\hat{\bm k}=\hat{\bm z}$ and put the photon momenta in the
	$xz$ plane:
	\begin{equation}
		\mu=\hat{\bm p}\cdot\hat{\bm k},
		\qquad
		\mu_f=\hat{\bm p}_f\cdot\hat{\bm k}
		=\frac{p\mu-k}{p_f}.
	\end{equation}
	With
	\begin{equation}
		e^{(+)}={\rm diag}(1,-1,0),
		\qquad
		e_{xy}^{(\times)}=e_{yx}^{(\times)}=1,
	\end{equation}
	the photon-polarization matrices are
	\begin{equation}
		\mathscr T^{(+)}
		=(\mu\mu_f-1)
		\begin{pmatrix}1&0\\0&1\end{pmatrix},
		\qquad
		\mathscr T^{(\times)}
		=(\mu-\mu_f)
		\begin{pmatrix}0&-1\\1&0\end{pmatrix}.
	\end{equation}
	Hence
	\begin{align}
		\mathscr R_T
		&\equiv\frac12\sum_{s,t,\lambda}
		|\mathscr T_{ts}^{(\lambda)}|^2
		=(1-\mu\mu_f)^2+(\mu-\mu_f)^2,
		\label{eq:phT-R}\\
		\overline{|\mathcal C_{if,\gamma T}|^2}
		&\equiv\frac12\sum_{s,t,\lambda}
		|\mathcal C_{if,\gamma T}^{(\lambda;ts)}|^2
		=g_\gamma^2p^2p_f^2\mathscr R_T .
		\label{eq:phT-Csum}
	\end{align}
	The sum is independent of the initial photon polarization.
	
	With the background treated as constant, energy conservation gives
	\begin{equation}
		p-p_f=c_Tk,
		\qquad
		s_\gamma\equiv p+p_f=2p-c_Tk,
	\end{equation}
	and
	\begin{align}
		pp_f(1-\mu\mu_f)
		&=\frac{1-c_T^2}{4}(s_\gamma^2+k^2),\\
		pp_f(\mu-\mu_f)
		&=\frac{1-c_T^2}{2}s_\gamma k.
	\end{align}
	Therefore
	\begin{equation}
		\overline{|\mathcal C_{if,\gamma T}|^2}
		=
		\frac{g_\gamma^2(1-c_T^2)^2}{16}
		\left(s_\gamma^4+6s_\gamma^2k^2+k^4\right),
		\qquad
		s_\gamma=2p-c_Tk .
		\label{eq:phT-Csum-shell}
	\end{equation}
	
	We take the initial state and the graviton number operator to be
	\begin{equation}
		\rho_{\rm in}
		=\frac12\sum_s|\bm p,s\rangle_\gamma{}_\gamma\!\langle\bm p,s|
		\otimes|0\rangle_T{}_T\!\langle0|,
		\qquad
		N_{\lambda,\bm k}
		=c_{\lambda,\bm k}^{\dagger}c_{\lambda,\bm k}.
	\end{equation}
	Writing
	\begin{equation}
		H_{I,{\rm Ch}}
		=\sum_{\lambda,\bm k}
		\left(c_{\lambda,\bm k}^{\dagger}J_{\lambda,\bm k}
		+c_{\lambda,\bm k}J_{\lambda,\bm k}^{\dagger}\right),
	\end{equation}
	and defining $H_j=H_{I,{\rm Ch}}(\eta_j)$ for $j=1,2$, the second-order
	in--in expression gives
	\begin{align}
		\langle N_{\lambda,\bm k}\rangle_{\rm Ch}^{(2)}
		&=-\int_{\eta_{\rm in}}^\eta {\D}\eta_2
		\int_{\eta_{\rm in}}^{\eta_2}{\D}\eta_1\,
		\langle[H_1,[H_2,N_{\lambda,\bm k}]]\rangle_0\\
		&=
		\int_{\eta_{\rm in}}^\eta {\D}\eta_1
		\int_{\eta_{\rm in}}^\eta {\D}\eta_2\,
		\langle J_{\lambda,\bm k}^{\dagger}(\eta_1)
		J_{\lambda,\bm k}(\eta_2)\rangle_\gamma .
	\end{align}
	Summing over the tensor polarizations gives
	\begin{equation}
		\langle N_{\bm k}^{(T)}\rangle_{\rm Ch}^{(2)}
		=
		\frac{pp_f\mathscr R_T}{V_c}
		\left|
		\int_{\eta_{\rm in}}^\eta {\D}\eta_1\,
		\frac{g_\gamma(\eta_1)}{a(\eta_1)}
		h_k^*(\eta_1)e^{i(p_f-p)\eta_1}
		\right|^2 .
		\label{eq:phT-N-finite}
	\end{equation}
	The relation $p-p_f=c_Tk$ has not been imposed in
	Eq.~\eqref{eq:phT-N-finite}.
	
	At leading WKB order,
	\begin{equation}
		h_k\simeq\frac{\exp[-i\int^\eta c_Tk\,\D\eta']}{\sqrt{2c_Tk}}.
	\end{equation}
	Over an interval in which the background changes negligibly, we define
	\begin{equation}
		L=\eta-\eta_{\rm in},
		\qquad
		T=a_*L,
		\qquad
		\Delta_*=p_f+c_{T*}k-p,
	\end{equation}
	\begin{equation}
		\mathcal W_L(\Delta)
		=\frac{4\sin^2(\Delta L/2)}{\Delta^2},
		\qquad
		\frac{\mathcal W_L(\Delta)}{L}
		\longrightarrow2\pi\delta(\Delta).
	\end{equation}
	When the conditions discussed below hold, the part of the graviton number
	that grows linearly with physical time gives the rate
	\begin{equation}
		\left.\dot N_{\bm k}^{(T)}\right|_{\rm Ch}
		=
		\frac{\pi g_{\gamma*}^2pp_f\mathscr R_T}
		{a_*^3V_c c_{T*}k}
		\delta(p-p_f-c_{T*}k),
		\label{eq:phT-mode-rate}
	\end{equation}
	and
	\begin{align}
		\left.\dot N_T\right|_{\gamma,{\rm Ch}}
		&=
		\frac\pi{a_*^3}
		\int\frac{{\D}^3k}{(2\pi)^3}
		\frac{\overline{|\mathcal C_{if,\gamma T}|^2}}
		{c_{T*}k\,pp_f}
		\delta(p-p_f-c_{T*}k),
		\label{eq:phT-Ndot}\\
		\left.\dot E_T\right|_{\gamma,{\rm Ch},{\rm prod}}
		&=
		\frac\pi{a_*^4}
		\int\frac{{\D}^3k}{(2\pi)^3}
		\frac{\overline{|\mathcal C_{if,\gamma T}|^2}}
		{pp_f}
		\delta(p-p_f-c_{T*}k).
		\label{eq:phT-Edot}
	\end{align}
	
	
	We use the physical momenta
	\begin{equation}
		P=\frac p{a_*},
		\qquad
		K=\frac k{a_*},
		\qquad
		P_f=|\bm P-\bm K|.
	\end{equation}
	For $0<c_T<1$,
	\begin{equation}
		P=P_f+c_TK,
		\qquad
		P_f^2=P^2+K^2-2PK\mu,
	\end{equation}
	hence
	\begin{equation}
		\mu_*^{(T)}(K)
		=c_T+\frac{1-c_T^2}{2P}K,
		\qquad
		K_{\rm kin}^{(T)}=\frac{2P}{1+c_T},
		\qquad
		P_f=P-c_TK .
		\label{eq:phT-cone}
	\end{equation}
	Moreover,
	\begin{equation}
		\delta(P-P_f-c_TK)
		=\frac{P_f}{PK}\delta(\mu-\mu_*^{(T)}).
		\label{eq:phT-jacobian}
	\end{equation}
	Set
	\begin{equation}
		K_{\max}^{(T)}
		=\min\!\left\{K_{\rm kin}^{(T)},K_{\rm UV}^{(T)}\right\}.
	\end{equation}
	Using energy conservation,
	\begin{equation}
		\overline{|\mathcal C_{if,\gamma T}(K)|^2}
		=
		\frac{g_\gamma^2(1-c_T^2)^2}{16}
		\left[(2P-c_TK)^4+6(2P-c_TK)^2K^2+K^4\right].
		\label{eq:phT-Cphysical}
	\end{equation}
	For
	$K_{\rm IR}^{(T)}<K<K_{\max}^{(T)}$,
	\begin{align}
		\frac{{\D}\dot N_T}{{\D} K}
		&=
		\frac{\ThetaH(1-c_T)}{4\pi c_TP^2}
		\overline{|\mathcal C_{if,\gamma T}(K)|^2},
		\label{eq:phT-Nspectrum}\\
		\frac{{\D}\dot E_T}{{\D} K}
		&=
		\frac{\ThetaH(1-c_T)}{4\pi P^2}
		K\,\overline{|\mathcal C_{if,\gamma T}(K)|^2},
		\qquad
		\frac{{\D}\dot E_T}{{\D} K}
		=c_TK\frac{{\D}\dot N_T}{{\D} K}.
		\label{eq:phT-Espectrum}
	\end{align}
	Therefore
	\begin{equation}
		\begin{aligned}
			\left.\dot E_T\right|_{\gamma,{\rm Ch},{\rm prod}}
			={}&
			\frac{\ThetaH(1-c_T)
				\ThetaH(K_{\max}^{(T)}-K_{\rm IR}^{(T)})
				g_\gamma^2(1-c_T^2)^2}{64\pi P^2}
			\\
			&\times
			\int_{K_{\rm IR}^{(T)}}^{K_{\max}^{(T)}}{\D} K\,K
			\left[(2P-c_TK)^4
			+6(2P-c_TK)^2K^2+K^4\right].
		\end{aligned}
		\label{eq:phT-power-integral}
	\end{equation}
	With
	\begin{equation}
		x=\frac KP,
	\end{equation}
	define
	\begin{equation}
		\Phi_c(x)
		=
		8x^2-\frac{32}{3}cx^3
		+6(1+c^2)x^4
		-\frac85c(c^2+3)x^5
		+\frac{c^4+6c^2+1}{6}x^6 ,
	\end{equation}
	for which
	\begin{equation}
		\Phi_c'(x)
		=
		x\left[(2-cx)^4+6x^2(2-cx)^2+x^4\right].
	\end{equation}
	Hence
	\begin{equation}
		\left.\dot E_T\right|_{\gamma,{\rm Ch},{\rm prod}}
		=
		\frac{\ThetaH(1-c_T)
			\ThetaH(K_{\max}^{(T)}-K_{\rm IR}^{(T)})
			g_\gamma^2(1-c_T^2)^2P^4}{64\pi}
		\left[
		\Phi_{c_T}\!\left(\frac{K_{\max}^{(T)}}P\right)
		-\Phi_{c_T}\!\left(\frac{K_{\rm IR}^{(T)}}P\right)
		\right].
		\label{eq:phT-power-exact}
	\end{equation}
	
	For
	\begin{equation}
		0<K_{\rm IR}^{(T)}<K_{\rm UV}^{(T)}
		\ll\min\!\left\{P,K_{\rm kin}^{(T)}\right\},
		\label{eq:phT-soft-window}
	\end{equation}
	\begin{equation}
		\overline{|\mathcal C_{if,\gamma T}|^2}
		=
		g_\gamma^2P^4(1-c_T^2)^2
		\left[1+\mathcal O\!\left(\frac KP\right)\right],
	\end{equation}
	and
	\begin{equation}
		\left.\dot E_T\right|_{\gamma,{\rm Ch},{\rm soft}}
		=
		\ThetaH(1-c_T)
		\frac{g_\gamma^2P^2(1-c_T^2)^2}{8\pi}
		\left[
		(K_{\rm UV}^{(T)})^2-(K_{\rm IR}^{(T)})^2
		\right]
		\left[1+\mathcal O\!\left(\frac{K_{\rm UV}^{(T)}}P\right)\right].
		\label{eq:phT-soft-power}
	\end{equation}
	Using Eq.~\eqref{eq:phT-normalization},
	\begin{align}
		\left.\dot E_T\right|_{\gamma,{\rm Ch},{\rm soft}}
		&=
		\ThetaH(1-c_T)
		\frac{P^2(\mathcal{G}_{T}-\mathcal{F}_{T})^2}{16\pi\mathcal{G}_{T}^3}
		\left[
		(K_{\rm UV}^{(T)})^2-(K_{\rm IR}^{(T)})^2
		\right]
		\left[1+\mathcal O\!\left(\frac{K_{\rm UV}^{(T)}}P\right)\right]
		\label{eq:phT-soft-Horndeski}\\
		&=
		\ThetaH(1-c_T)
		\frac{P^2(\mathcal{G}_{T}-\mathcal{F}_{T})^2}{16\pi\mathcal{F}_{T}\mathcal{G}_{T}^2}
		\left[
		(\Omega_{\rm UV}^{(T)})^2-(\Omega_{\rm IR}^{(T)})^2
		\right]
		\left[1+\mathcal O\!\left(\frac{\Omega_{\rm UV}^{(T)}}{c_TP}\right)\right],
		\qquad
		\Omega_A^{(T)}=c_TK_A^{(T)} .
		\label{eq:phT-soft-frequency}
	\end{align}
	Since the photon has energy $P$ and travels at unit speed,
	\begin{equation}
		\left.\dot P\right|_{\rm Ch}
		=-\left.\dot E_T\right|_{\gamma,{\rm Ch},{\rm prod}},
		\qquad
		\left.\frac{{\D} P}{{\D}\ell_{\rm phys}}\right|_{\rm Ch}
		=-\left.\dot E_T\right|_{\gamma,{\rm Ch},{\rm prod}} .
	\end{equation}

	The tensor WKB conditions are
	\begin{equation}
		\frac{|z_\gamma'/z_\gamma|}{c_Tk}\ll1,
		\qquad
		\frac{|z_\gamma''/z_\gamma|}{c_T^2k^2}\ll1,
		\qquad
		\frac{|c_T'|}{c_T^2k}\ll1,
		\qquad
		\frac{|c_T''|}{c_T^3k^2}\ll1.
		\label{eq:phT-WKB}
	\end{equation}
	To use a rate over a physical time $T$, the background must change little
	and the interval must be long enough to use the delta function.
	For $d_-^{(T)}(K)>0$, the conditions include
	\begin{equation}
		T^{-1}\ll
		\min\!\left\{c_TK,d_-^{(T)}(K)\right\},
		\qquad
		T^2\sup_{\rm win}|K\dot c_T|\ll1,
		\qquad
		T\ll t_{\rm var},\Gamma^{-1},
		\label{eq:phT-rate-window}
	\end{equation}
	where
	\begin{equation}
		d_-^{(T)}(K)=P-c_TK-|P-K|.
	\end{equation}
	Here $\sup_{\rm win}$ denotes the largest value over the time interval.
	When $d_-^{(T)}$ is close to zero, use the finite-time expression in
	Eq.~\eqref{eq:phT-N-finite}, unless the contribution from these momenta
	has been shown to be negligible in the calculated rate.
	
	For the abrupt start and end of the time integral used here, these
	conditions alone do not ensure a small relative error when the amplitude
	in Eq.~\eqref{eq:phT-Csum-shell} is small. At fixed physical $K$, define
	$\Delta=P_f+c_TK-P$, $d_+=(1+c_T)K$, and
	$\mathscr F_K(\Delta)=P^2P_f^2\mathscr R_T$, with
	$P_f=P-c_TK+\Delta$. Here the angles in Eq.~\eqref{eq:phT-R} are
	evaluated without setting $\Delta=0$. For the total energy produced during
	$T$, divided by $T$, to agree with the rate above, we also require
	\begin{equation*}
		\left|
		\int_{-d_-^{(T)}}^{d_+}\D\Delta\,
		\mathscr F_K(\Delta)
		\frac{1-\cos(T\Delta)}{\pi T\Delta^2}
		-\mathscr F_K(0)\right|\ll\mathscr F_K(0),
	\end{equation*}
	or a small relative error after integration over the momenta included
	in the calculation. If the predicted power is zero, use an absolute
	error bound instead.
	
	For fixed $0<K/P<1$ and $c_T$ close to one, the contribution from the finite
	start and end times, relative to the contribution that grows linearly with
	$T$, can be of order $[PT(1-c_T)^2]^{-1}$. The condition
	$Td_-^{(T)}\gg1$ alone does not make this small. These contributions must
	either be shown to be small, or separated from the radiation that grows
	linearly with time by specifying how the photon is prepared and how the
	radiation is measured. The rates above therefore need not equal the full
	finite-time energy divided by $T$.
	
	For $c_T>1$, positivity of the final photon energy requires $K\le P/c_T$,
	while
	\begin{equation}
		\mu_*^{(T)}-1
		=(c_T-1)\left[1-\frac{1+c_T}{2P}K\right]
		\geq\frac{(c_T-1)^2}{2c_T}>0,
	\end{equation}
	so no emission angle satisfies energy conservation, and Cherenkov
	radiation is absent. For $c_T=1$ the matrix element in
	Eq.~\eqref{eq:phT-Csum-shell} vanishes.
	
	Finally, the result for $K\ll P$ agrees with the massive point-particle
	tensor rate as $m\to0$ at fixed energy:
	\begin{equation}
		\lim_{\substack{m\to0,\ \gamma m=P\\ \beta\to1}}
		\frac{m^2\gamma^2}{16\pi\beta\mathcal{G}_{T}}
		(\beta^2-c_T^2)^2
		\left[(K_{\rm UV}^{(T)})^2-(K_{\rm IR}^{(T)})^2\right]
		=
		\frac{P^2(1-c_T^2)^2}{16\pi\mathcal{G}_{T}}
		\left[(K_{\rm UV}^{(T)})^2-(K_{\rm IR}^{(T)})^2\right].
		\label{eq:phT-null-check}
	\end{equation}
	The mass dimensions are
	\begin{equation}
		[g_\gamma]=-1,\qquad [P]=[K]=1,\qquad
		[\dot E_T]=2,
	\end{equation}
	as required.
	
	\bibliographystyle{JHEPmod}
	\bibliography{refs}
	
\end{document}